\documentclass[aps, prx, preprint, superscriptaddress]{revtex4-2}
\usepackage{amsmath,hyperref,amssymb,amsfonts,graphicx, multirow, color, bm,textcomp,mathtools}
\usepackage{paralist}
\usepackage[all,cmtip]{xy}
\usepackage{mathrsfs}
\usepackage{threeparttable,dsfont,bbm}
\usepackage{comment}
\usepackage{dcolumn}
\usepackage{array,tabularx}
\usepackage{booktabs}
\usepackage{adjustbox}
\usepackage[normalem]{ulem}

\newcommand{\FeNbx}{Fe$_{1/4}$NbSe$_2$}

\newcommand{\MSG}{$P6_3'/m'm'c$}

\begin{document}

\title{\texorpdfstring
{Intercalant-Induced Altermagnetism and Kagome Modulation in Transition Metal Dichalcogenide Fe$_{1/4}$NbSe$_2$}
{Intercalant-Induced Altermagnetism and Kagome Modulation in Transition Metal Dichalcogenide Fe1/4NbSe2}}

\author{Avinash Sah}
\affiliation{Department of Physics and Astronomy, University of Missouri, Columbia, Missouri 65211, USA}

\author{Bingjun Shi}
\affiliation{Department of Physics and Astronomy, Missouri University of Science and Technology, Rolla, Missouri 65409, USA}

\author{Cheng Zhang}
\affiliation{Department of Physics and Astronomy, University of Missouri, Columbia, Missouri 65211, USA}

\author{Manoj Gadtoula}
\affiliation{Department of Physics and Astronomy, University of Missouri, Columbia, Missouri 65211, USA}

\author{Clayton Conner}
\affiliation{Department of Physics and Astronomy, University of Missouri, Columbia, Missouri 65211, USA}

\author{Narendirakumar Narayanan}
\affiliation{University of Missouri Research Reactor (MURR), University of Missouri, Columbia, Missouri 65211, USA}
\affiliation{MU Materials Science \& Engineering Institute, University of Missouri, Columbia, Missouri 65211, USA}

\author{Hoyeon Jeon}
\affiliation{Materials Sciences and Technology Division, Oak Ridge National Laboratory, Oak Ridge, Tennessee 37830, USA}

\author{An-Ping Li}
\affiliation{Materials Sciences and Technology Division, Oak Ridge National Laboratory, Oak Ridge, Tennessee 37830, USA}

\author{Zheng Gai}
\affiliation{Materials Sciences and Technology Division, Oak Ridge National Laboratory, Oak Ridge, Tennessee 37830, USA}

\author{Steven Kelley}
\affiliation{Department of Chemistry, University of Missouri, Columbia, Missouri 65211, USA}

\author{Dilan M. Gamachchi}
\affiliation{University of Missouri Research Reactor (MURR), University of Missouri, Columbia, Missouri 65211, USA}

\author{Indeewari M. Karunarathne}
\affiliation{University of Missouri Research Reactor (MURR), University of Missouri, Columbia, Missouri 65211, USA}

\author{Halyna Hodovanets}
\affiliation{Department of Physics and Astronomy, Missouri University of Science and Technology, Rolla, Missouri 65409, USA}

\author{Hyunsoo Kim}
\affiliation{Department of Physics and Astronomy, Missouri University of Science and Technology, Rolla, Missouri 65409, USA}

\author{Jacob Cook}
\affiliation{Materials Sciences and Technology Division, Oak Ridge National Laboratory, Oak Ridge, Tennessee 37830, USA}

\author{Pavlo Sukhachov}
\affiliation{Department of Physics and Astronomy, University of Missouri, Columbia, Missouri 65211, USA}
\affiliation{MU Materials Science \& Engineering Institute, University of Missouri, Columbia, Missouri 65211, USA}

\author{Andrew C. Meng}
\affiliation{Department of Physics and Astronomy, University of Missouri, Columbia, Missouri 65211, USA}
\affiliation{MU Materials Science \& Engineering Institute, University of Missouri, Columbia, Missouri 65211, USA}

\author{Tom Heitmann}
\affiliation{Department of Physics and Astronomy, University of Missouri, Columbia, Missouri 65211, USA}
\affiliation{University of Missouri Research Reactor (MURR), University of Missouri, Columbia, Missouri 65211, USA}
\affiliation{MU Materials Science \& Engineering Institute, University of Missouri, Columbia, Missouri 65211, USA}

\author{Yew San Hor}
\affiliation{Department of Physics and Astronomy, Missouri University of Science and Technology, Rolla, Missouri 65409, USA}

\author{Guang~Bian}\email{Corresponding Author: Guang Bian, biang@missouri.edu}
\affiliation{Department of Physics and Astronomy, University of Missouri, Columbia, Missouri 65211, USA}
\affiliation{MU Materials Science \& Engineering Institute, University of Missouri, Columbia, Missouri 65211, USA}

\newpage

\begin{abstract}{\bf Tunability of layered transition metal dichalcogenides through magnetic intercalation offers an important platform to engineer lattice geometry, electronic states, and magnetic order. In this work, using combined experimental and theoretical methods, we investigate intercalant-induced altermagnetism and kagome reconstruction in \FeNbx. Structural characterization establishes a highly ordered intercalant superlattice that reconstructs the Nb and Se sublattices into effective kagome networks. This effective kagome modulation is then visualized through bias-dependent scanning tunneling microscopy imaging and supported by weakly dispersive bands in the electronic structure. Furthermore, our magnetic and transport measurements combined with single-crystal neutron diffraction establish A-type antiferromagnetic order below the N\'eel temperature of 145~K. Density functional theory supports this antiferromagnetic ground state and reveals momentum-dependent spin splitting characteristic of a $\boldsymbol{g}$-wave altermagnet. Photoemission measurements show dispersion qualitatively consistent with calculations. These results establish \FeNbx\ as a promising platform to realize kagome bands and altermagnetic order and open avenues to explore spin-dependent transport for spintronic applications in magnetically intercalated layered van der Waals materials.}\end{abstract}

\maketitle

\newpage
\section*{Introduction}
Layered transition metal dichalcogenides (TMDs) of the form $YZ_2$ ($Y=$ transition metal; $Z=$ chalcogen) are one of the most versatile platforms in quantum materials research. Their weakly bonded van der Waals (vdW) layers can be exfoliated, stacked, and chemically modified with remarkable flexibility~\cite{Manzeli-TMDsReview-2017}. In addition, their coupled electronic and structural degrees of freedom support a rich variety of phases, including metastable polymorphs~\cite{GADTOULA2026102238}, charge density waves (CDWs)~\cite{Hwang-CDW-TMDs-2024, Rossnagel-CDWTMDs-2011}, Ising superconductivity~\cite{Xi-Cao-IsingSCNbSe2-2016}, and thickness and composition tuned magnetic phases~\cite{Kushwaha2025CrTeMonolayers,Conner2025CrTe2,conner2026complexmagneticphasesunconventional}. One of the key ways to tune the properties and phases of TMDs is intercalation, the insertion of foreign atoms into the vdW gaps, which simultaneously modifies the carrier density and the crystal symmetry and, if the intercalants are magnetic, introduces local moments into an otherwise nonmagnetic host~\cite{FriendYoffe1987, Parkin1980, Yang2024}. When magnetic $3d$ transition metals are intercalated into the 2H phase of nonmagnetic hosts at a concentration $x=1/4$, they order into a $2\times2$ in-plane superstructure, yielding quarter-intercalated TMD compounds with a doubled in-plane unit cell and a well-defined magnetic sublattice~\cite{Kouarta2019, Lawrence2023Fe14NbS2, regmi1, dayroberts2026altermagneticmaterialslibraryintercalated, Sah2026Altermagnetism}. Magnetically intercalated TMDs have been of great interest for antiferromagnetic (AFM) spintronics, with recent reports on current-induced switching and giant exchange bias in Fe-intercalated NbS$_2$~\cite{Nair2020, Maniv2021}, rich composition-dependent magnetic phase behavior~\cite{Xie2022JACS, PhysRevB.110.144420, Mandujano2025_JACS147_44926}, and, most recently, by the identification of Co-intercalated TMDs as altermagnets through combined neutron, spectroscopic, local-probe, and \textit{ab initio} studies~\cite{regmi1, dale2026relativisticnonrelativisticspinsplitting, graham2025localprobeevidencesupporting, candelora2025discoveryintertwinedspincharge, devita2026robustspinsplittingfermiology, Sprague2026}.

Beyond their appeal for spintronics, these compounds sit at the intersection of kagome-lattice physics and altermagnetism. The kagome lattice, a two-dimensional (2D) network of corner-sharing triangles, hosts flat bands arising from destructive quantum interference together with Dirac crossings~\cite{Yin2022}. Examples of materials hosting such flat bands include ferromagnetic (FM) Fe$_3$Sn$_2$ with massive Dirac fermions~\cite{Ye2018}, superconducting CsV$_3$Sb$_5$ with topologically nontrivial bands~\cite{Ortiz2020}, as well as CoSn and YMn$_6$Sn$_6$~\cite{Kang2020, Li2021}. Kagome lattices can also be generated chemically, as seen in self-intercalated Co$_9$Te$_{16}$, where ordered intercalants convert a triangular host into a kagome lattice whose flat-band states have been imaged by scanning tunneling microscopy (STM)~\cite{Wu2024Co9Te16}. In the $1/4$-intercalated TMD compounds, the $2\times2$ intercalant ordering has a similar consequence, where one of every four host-metal sites lies directly between the intercalants and couples to them, which reduces its role in in-plane hopping, so that the remaining three host-metal sites form an effective kagome lattice with weakly dispersive bands~\cite{Sah2026Altermagnetism}.

In addition to kagome physics, these compounds can host altermagnetism, a recently established class of collinear magnetic order distinct from both ferromagnetism and conventional antiferromagnetism. Momentum-dependent spin splitting in collinear antiferromagnets without spin-orbit coupling (SOC) was identified in earlier theoretical studies~\cite{Hayami-Kusunose-MomentumDependentSpinSplitting-2019, Yuan-Zunger:2020, Smejkal-Sinova:2020}, however, its systematic classification from spin-group symmetry analysis was only established recently~\cite{Smejkal-Jungwirth-ConventionalFerromagnetismAntiferromagnetism-2022, Chen-Liu-EnumerationRepresentationTheory-2024, Cheong2025AltermagnetismClassification}. In an altermagnet, opposite-spin sublattices are related by a crystal rotation (or mirror) rather than by simple translation or inversion. This lifts Kramers spin degeneracy and produces momentum-dependent spin splitting that alternates in sign across the Brillouin zone with even-parity ($d$-, $g$-, or $i$-wave) symmetry even without SOC~\cite{Jungwirth-Smejkal-AltermagnetismUnconventionalSpinordered-2025}. Evidence for altermagnetic spin splitting has been shown through angle-resolved photoemission spectroscopy (ARPES) in various compounds such as MnTe~\cite{Krempasky-Jungwirth:2024, PhysRevLett.132.036702}, CrSb~\cite{Reimers-Jourdan:2023, Ding-Shen-LargeBandsplittingWave-2024}, and as well as in layered metallic compounds~\cite{Jiang-Qian-MetallicRoomtemperatureDwave-2025, Zhang-Chen-CrystalsymmetrypairedSpinValley-2025}. A promising but less explored family of candidates is the $1/4$-intercalated TMDs. While systematic first-principles studies of this family find both FM and AFM ground states across the series~\cite{PhysRevB.107.184429}, recent surveys predict many of these compounds as altermagnetic candidates~\cite{dayroberts2026altermagneticmaterialslibraryintercalated, Sah2026Altermagnetism}, with the A-type order governed by a competition between interlayer superexchange and carrier-mediated Ruderman--Kittel--Kasuya--Yosida (RKKY) interactions. Although several $1/4$-intercalated compounds are expected to host an altermagnetic ground state, experimental studies have so far focused mostly on the Co-intercalated TMDs~\cite{regmi1, Sprague2026,devita2026robustspinsplittingfermiology}, whereas the Fe-intercalated NbSe$_2$, for which first-principles calculations predict an AFM ground state~\cite{Kouarta2019, Sah2026Altermagnetism,dayroberts2026altermagneticmaterialslibraryintercalated}, has remained largely unexplored. Compared with its Co counterpart, which hosts high-spin Co$^{2+}$ ($3d^7$, $S=3/2$), the Fe-intercalated compound is expected to carry a larger local spin moment associated with high-spin Fe$^{2+}$ ($3d^6$, $S=2$). Its proximity to half-filling may also favor stronger local electronic correlations, making it an appealing platform to explore the coexistence of kagome bands and compensated magnetic order.  However, direct determination of the magnetic structure of \FeNbx, experimental verification of its altermagnetic order, and the visualization of its intercalant-induced kagome-modulated electronic structure have been lacking.

In this work, we synthesize single-crystal \FeNbx\ using chemical vapor transport (CVT) and establish intercalant-induced kagome modulation coexisting with A-type AFM order that satisfies the symmetry conditions for altermagnetism. Single-crystal X-ray diffraction (SC-XRD), high-angle annular dark-field scanning transmission electron microscopy (HAADF-STEM), and STM establish a well-ordered $2\times2$ superstructure within the preserved 2H-NbSe$_2$ host. XRD and bias-dependent STM imaging, combined with density functional theory (DFT)-simulated topographs, reveal the intercalant-induced inequivalence of the surface Se sublattices, and orbital- and site-resolved calculations further reveal kagome-derived weakly dispersive bands linked to the reconstructed Nb and Se kagome sublattices. Below the N\'eel temperature $T_{\mathrm{N}}=145$~K, magnetic and transport measurements reveal AFM order. Complementing this, single-crystal neutron diffraction identifies an A-type AFM structure with magnetic space group (MSG) \MSG, consistent with the magnetic order required for altermagnetic spin splitting. DFT calculations confirm this altermagnetic ground state and reveal momentum-dependent spin splitting away from the symmetry-protected nodal planes, with bands that are consistent with photoemission dispersions. Together, these results establish \FeNbx\ as a platform in which intercalant ordering induces the emergence of kagome-derived weakly dispersive bands and altermagnetism through compensated AFM order.

\section*{Results and Discussion}
 
\subsection*{Crystal structure and ordered Fe superstructure}
 
\begin{figure}
\includegraphics[width=1.0\linewidth]{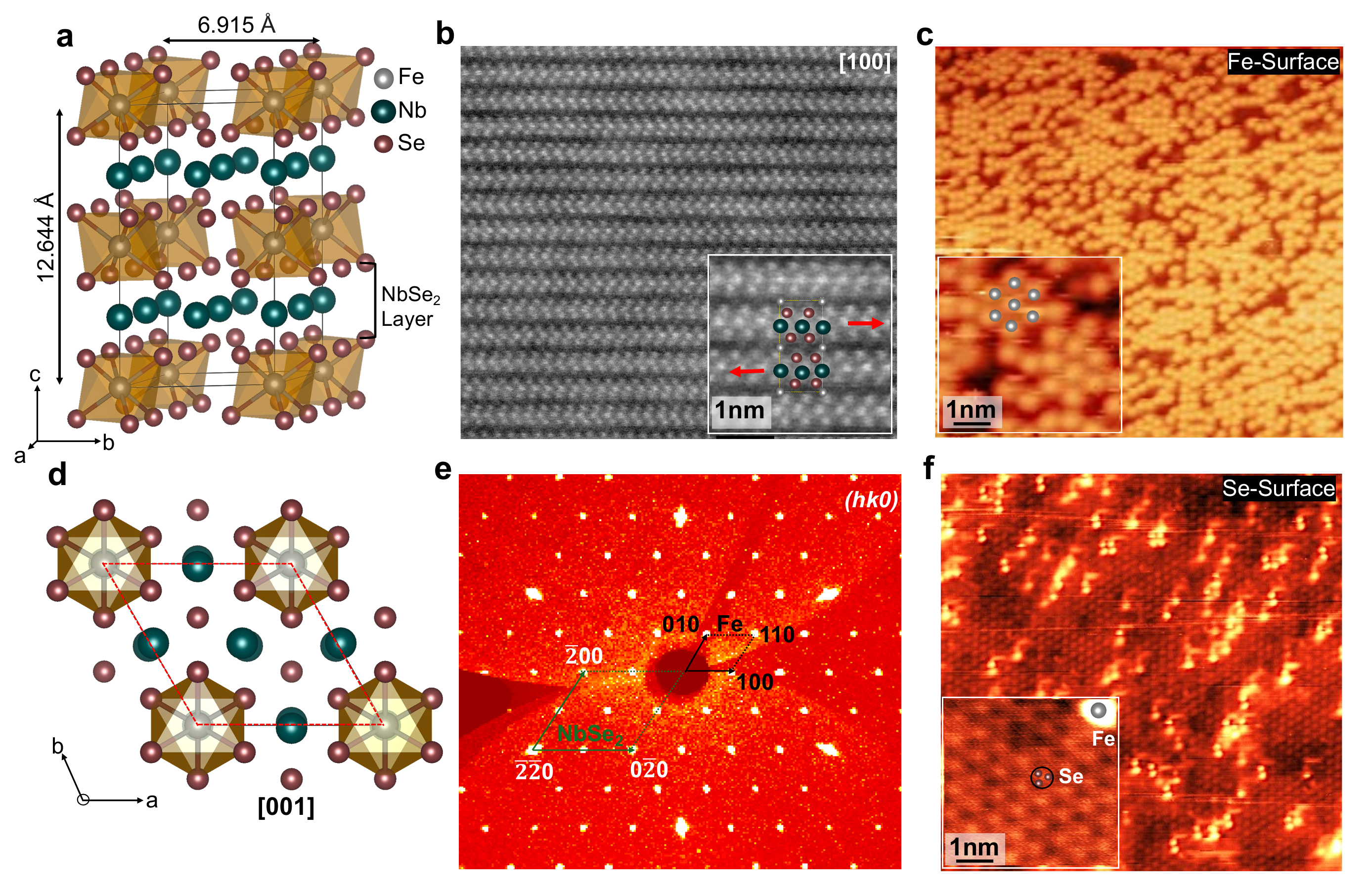}
\caption{\sffamily
\textbf{Structural characterization of Fe$_{1/4}$NbSe$_2$.}
\textbf{a} Side view of the SC-XRD-refined crystal structure, highlighting the FeSe$_6$ octahedral coordination and NbSe$_2$ layer, with the in-plane ($a$) and out-of-plane ($c$) lattice parameters indicated.
\textbf{b} HAADF-STEM image acquired along the $[100]$ zone axis. Inset: enlarged image with an overlaid atomic structural model.
\textbf{c} STM topograph of the Fe-terminated surface over a $30\times30\,\mathrm{nm}^{2}$ area, acquired at $V_{\mathrm{bias}}=+1\,\mathrm{V}$ and $I=10\,\mathrm{pA}$. Inset: $5\times5\,\mathrm{nm}^{2}$ image acquired at the same bias and current, with the Fe atomic arrangement overlaid.
\textbf{d} Top view of the crystal structure along the $[001]$ direction.
\textbf{e} SC-XRD precession image of the $(hk0)$ zone, indexed in the space group $P6_3/mmc$, showing reflections from the NbSe$_2$ host lattice (green) and the Fe superstructure (black).
\textbf{f} STM topograph of the Se-terminated surface over a $30\times30\,\mathrm{nm}^{2}$ area, acquired at $V_{\mathrm{bias}}=+1\,\mathrm{V}$ and $I=50\,\mathrm{pA}$. Inset: $5\times5\,\mathrm{nm}^{2}$ image acquired at $V_{\mathrm{bias}}=+1\,\mathrm{V}$ and $I=500\,\mathrm{pA}$, showing the Se lattice and a high-intensity Fe adatom.
Scale bars in the insets: $1\,\mathrm{nm}$ in \textbf{b,c,f}.
STEM measurements were done at 80~K, and all STM measurements were done at 4.7~K.}
\label{fig:1}
\end{figure}

Here, we first establish the bulk crystal structure and long-range intercalant ordering of \FeNbx\
(Fig.~\ref{fig:1}). SC-XRD shows that the compound crystallizes in the hexagonal space group $P6_3/mmc$ (No.~194) of the 2H-NbSe$_2$ host, with refined lattice parameters $a=b=6.9147(2)$~\AA\ and $c=12.6445(5)$~\AA\ at 300~K. The doubled in-plane lattice parameter of the superstructure relative to pristine 2H-NbSe$_2$ ($a_0\approx3.45$~\AA) arises from the $2\times2$ ordering of the Fe intercalants in the vdW gaps. The side view of the XRD-refined structure in Fig.~\ref{fig:1}\textbf{a} shows Fe atoms occupying octahedral sites within the vdW gaps. Each Fe is coordinated by six Se atoms, three from the trilayer above and three from the trilayer below, forming an FeSe$_6$ octahedron that bridges adjacent Se--Nb--Se trilayers. In the refined structure, Fe occupies the $2a$ Wyckoff sites at $(0,0,0)$ and $(0,0,1/2)$. The two Fe atoms per unit cell therefore reside in successive gaps and are vertically aligned along $c$, whereas the surrounding Se--Nb--Se coordination changes between successive gaps according to the 2H stacking. Cross-sectional HAADF-STEM imaging along the $[100]$ zone axis in Fig.~\ref{fig:1}\textbf{b} resolves the layered structure in real space and confirms that the 2H stacking of the NbSe$_2$ host is preserved upon intercalation. The top view of the refined XRD structure in Fig.~\ref{fig:1}\textbf{d} illustrates the in-plane $2\times2$ Fe superstructure. The $(hk0)$ zone precession image in Fig.~\ref{fig:1}\textbf{e} shows $2\times2$ superlattice reflections along with the fundamental Bragg peaks of NbSe$_2$. This superstructure is consistent with Fe occupying one-quarter of the octahedral sites in the vdW gaps in an ordered arrangement. The sharp superlattice reflections support long-range ordering of the Fe sublattice, while the $(0kl)$ zone map in Supplementary Fig.~S2 further provides evidence for ordering along $c$. STM imaging of \FeNbx~further provides atomically resolved evidence of hexagonal order at the surface. In situ cleavage exposes atomically flat $(001)$ terraces with two distinct surface terminations, corresponding to the Fe intercalant layer in Fig.~\ref{fig:1}\textbf{c} and the Se layer of the host in Fig.~\ref{fig:1}\textbf{f}. STM topographic imaging of the Fe termination reveals a hexagonal lattice with an in-plane periodicity of $6.922$~\AA, reflecting the Fe superstructure. This termination additionally exhibits irregular dark patches within an otherwise continuous superlattice, which we attribute to cleavage-induced Fe vacancies in the surface intercalant layer.  The Se termination (inset of Fig.~\ref{fig:1}\textbf{f}), by contrast, exhibits a periodicity of $3.488$~\AA, corresponding to the $1\times1$ lattice of the NbSe$_2$ host. Both values agree closely with the XRD lattice parameters. Together, XRD, HAADF-STEM, and STM establish a well-ordered bulk and surface structure of Fe and the preserved 2H host, providing the structural basis for the effective kagome reconstruction and altermagnetism.
 
\subsection*{Electronic signature of intercalant-induced effective kagome reconstruction}
 
\begin{figure}
\includegraphics[width=1.0\linewidth]{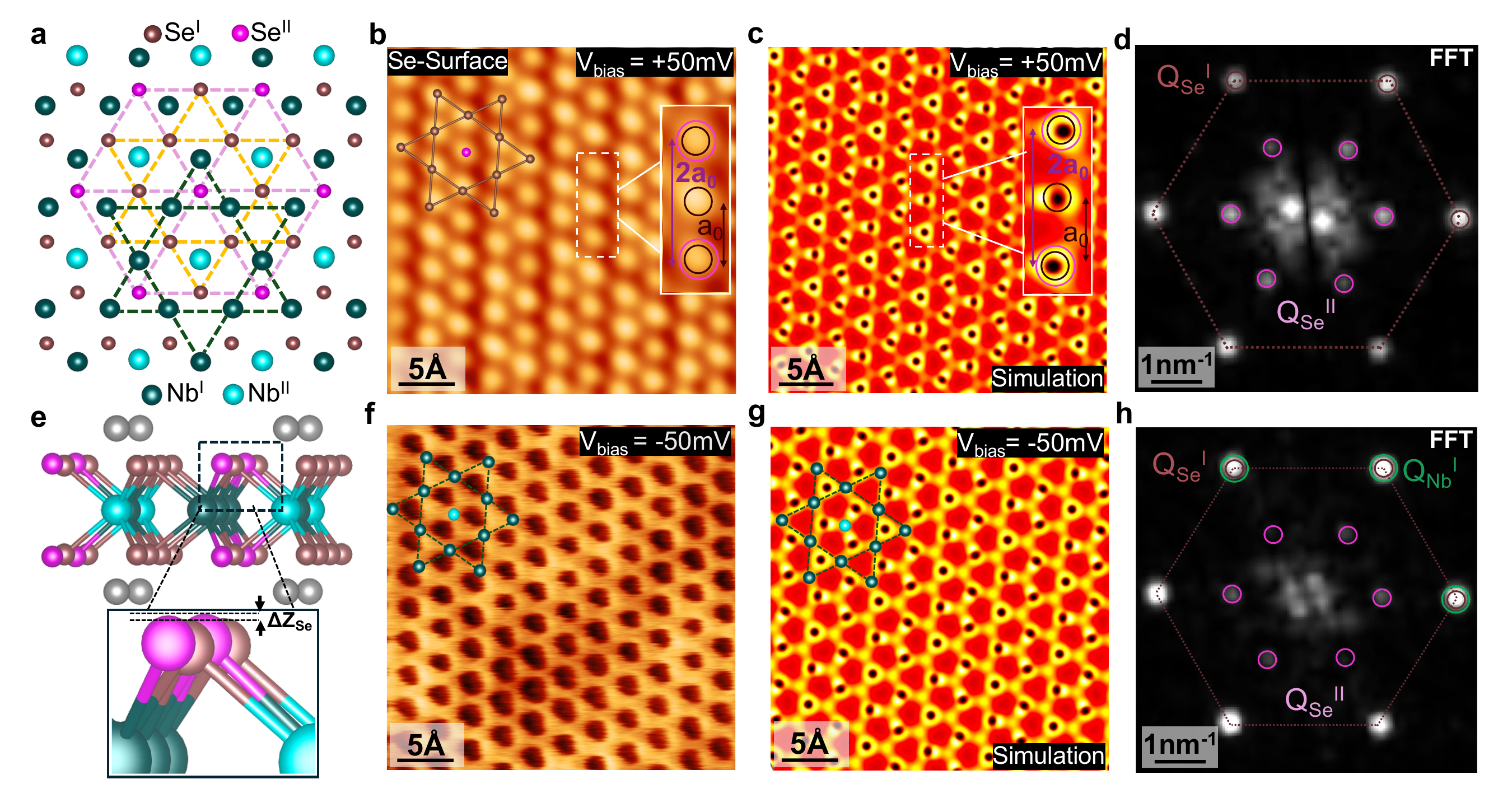}
\caption{\sffamily
\textbf{STM surface contrast associated with the intercalant-induced reconstruction in Fe$_{1/4}$NbSe$_2$.}
\textbf{a} Top-view structural model showing the Se$^{\mathrm{I}}$ kagome sites, Se$^{\mathrm{II}}$ hexagonal sites, and underlying Nb$^{\mathrm{I}}$ kagome and Nb$^{\mathrm{II}}$ hexagonal sites.
\textbf{b} STM topograph of the Se-terminated surface, acquired at $V_{\mathrm{bias}}=+50\,\mathrm{mV}$ and $I=50\,\mathrm{pA}$. The atomic overlay in \textbf{b} indicates the Se$^{\mathrm{I}}$ kagome network and Se$^{\mathrm{II}}$ site.
\textbf{c} Simulated topograph of Se layer at $V_{\mathrm{bias}}=+50\,\mathrm{mV}$. Insets in \textbf{b,c} highlight the $a_0$ and $2a_0$ periodicities.
\textbf{d} Fast Fourier transform (FFT) of the experimental STM image in \textbf{b}, with the reciprocal-space features $Q_{\mathrm{Se}}^{\mathrm{I}}$ and $Q_{\mathrm{Se}}^{\mathrm{II}}$ marked.
\textbf{e} Side-view structural model and enlarged view illustrating the height difference, $\Delta z_{\mathrm{Se}}$, between the Se$^{\mathrm{I}}$ and Se$^{\mathrm{II}}$ sites associated with the intercalant-induced lattice distortion.
\textbf{f} STM topograph of the Se-terminated surface, acquired at $V_{\mathrm{bias}}=-50\,\mathrm{mV}$ and $I=50\,\mathrm{pA}$.
\textbf{g} Simulated topograph of Se layer at $V_{\mathrm{bias}}=-50\,\mathrm{mV}$, reproducing the change in surface contrast upon bias reversal. Overlays in \textbf{f,g} indicate the projected positions of the underlying Nb$^{\mathrm{I}}$ kagome network and Nb$^{\mathrm{II}}$ site.
\textbf{h} FFT of the experimental STM image in \textbf{f}, with $Q_{\mathrm{Se}}^{\mathrm{I}}$ and $Q_{\mathrm{Se}}^{\mathrm{II}}$ marked as in \textbf{d}. The additional green markers indicate $Q_{\mathrm{Nb}}^{\mathrm{I}}$, which coincides with $Q_{\mathrm{Se}}^{\mathrm{I}}$ in reciprocal space.
Scale bars: $5\,\text{\AA}$ in \textbf{b,c,f,g} and $1\,\mathrm{nm}^{-1}$ in the FFT images in \textbf{d,h}. All STM measurements were performed at $4.7\,\mathrm{K}$.
}
\label{fig:2}
\end{figure}

A central structural consequence of the $2\times2$ intercalation is the emergence of effective kagome sublattices within the host layers. Within each trilayer, one of the four Nb sites per supercell, Nb$^{\mathrm{II}}$, is positioned directly between the Fe atoms of the adjacent vdW gaps in Figs.~\ref{fig:2}\textbf{a,e}, and its coupling to these Fe atoms reduces its participation in in-plane hopping~\cite{Sah2026Altermagnetism}. The remaining three Nb$^{\mathrm{I}}$ sites per supercell stay connected through corner-sharing triangles. Because removing one site in four from a triangular lattice in a $2\times2$ pattern yields a kagome lattice, the Nb$^{\mathrm{I}}$ atoms constitute an effective kagome network within the Nb plane. This reconstruction propagates to the surface Se layer, where the Se atoms separate into two inequivalent sublattices. The Se$^{\mathrm{I}}$ atoms occupy the kagome positions, whereas the Se$^{\mathrm{II}}$ atoms, one per supercell, form a hexagonal net with lattice constant $2a_0$ (Fig.~\ref{fig:2}\textbf{a}). The side-view model in Fig.~\ref{fig:2}\textbf{e} illustrates how this distortion is transmitted to the surface. With Nb$^{\mathrm{II}}$ pinned by the Fe atoms above and below, the neighboring Nb$^{\mathrm{I}}$ atoms relax laterally around it. This relaxation displaces the Se$^{\mathrm{II}}$ atoms outward, such that they protrude by $\Delta z_{\mathrm{Se}}\approx8$~pm relative to the Se$^{\mathrm{I}}$ atoms in both the XRD-refined and DFT-relaxed structures. As there is a single Se$^{\mathrm{II}}$ atom per supercell, the resulting height corrugation has a period of $2a_0$ and is commensurate with the intercalant superstructure. The $2a_0$ modulation created by this protrusion is visible in the STM topographs, as discussed below.
 
Figures~\ref{fig:2}\textbf{b,f} show bias-dependent STM topographs of the Se-terminated surface. At $V_{\mathrm{bias}}=+50$~mV (Fig.~\ref{fig:2}\textbf{b}), the topograph reveals a clear $2a_0$ modulation of the Se surface, with the Se$^{\mathrm{I}}$ atoms appearing in trimer-like units. The $a_0$ and $2a_0$ periodicities are marked in the insets of Figs.~\ref{fig:2}\textbf{b,c}. This trimer modulation is the surface fingerprint of the intercalant-induced reconstruction of the Se surface. The Fe-pinned Nb$^{\mathrm{II}}$ sites and the relaxation of the surrounding Nb$^{\mathrm{I}}$ atoms render the Se$^{\mathrm{I}}$ and Se$^{\mathrm{II}}$ sites inequivalent, both in height and in their contribution to the density of states (DOS). The simulated STM topograph of the relaxed Se layer at the same bias (Fig.~\ref{fig:2}\textbf{c}) reproduces the trimer-like modulation, confirming that it originates from the ordered Fe intercalation. At $V_{\mathrm{bias}}=-50$~mV (Fig.~\ref{fig:2}\textbf{f}), Nb-derived states extending through the Se layer begin to contribute to the contrast alongside the Se lattice, as also captured by the simulation in Fig.~\ref{fig:2}\textbf{g}. The additional contrast follows the projected positions of the Nb$^{\mathrm{I}}$ kagome network, as indicated by the atomic overlays in Figs.~\ref{fig:2}\textbf{f,g}. Its correspondence with the simulated contrast provides real-space support for kagome modulation associated with the underlying Nb layer. This bias dependence indicates that the contrast reflects the energy-dependent weight of Nb and Se states in the local density of states (LDOS) near $E_{\mathrm{F}}$ rather than a change in surface structure. The $2a_0$ modulation is likewise evident in the corresponding fast Fourier transforms (FFTs) in Figs.~\ref{fig:2}\textbf{d,h}. Two sets of peaks are present in the FFTs at both biases. The primary Bragg peaks, $\mathbf{Q}_{\mathrm{Se}}^{\mathrm{I}}$, correspond to the atomic lattice of the Se surface. The additional peaks at $\mathbf{Q}_{\mathrm{Se}}^{\mathrm{II}}=\tfrac{1}{2}\mathbf{Q}_{\mathrm{Se}}^{\mathrm{I}}$ correspond to a real-space period of $2a_0$, matching the periodicity of the protruding Se$^{\mathrm{II}}$ atoms, consistent with the height difference and electronic inequivalence between the Se$^{\mathrm{I}}$ and Se$^{\mathrm{II}}$ sublattices. The $\mathbf{Q}_{\mathrm{Se}}^{\mathrm{II}}$ peaks persist at both biases, demonstrating the robustness of the $2a_0$ surface modulation. In addition, the Nb$^{\mathrm{I}}$ and Se$^{\mathrm{I}}$ kagome networks share the same in-plane translational periodicity, allowing their Fourier contributions to overlap at $\mathbf{Q}_{\mathrm{Nb}}^{\mathrm{I}}=\mathbf{Q}_{\mathrm{Se}}^{\mathrm{I}}$ in Fig.~\ref{fig:2}\textbf{h}. Line profiles through these shared peaks show enhanced Fourier amplitudes at $-50$~mV compared with $+50$~mV (Supplementary Fig.~S5). The enhanced Fourier amplitudes and Nb$^{\mathrm{I}}$-site contrast at $-50$~mV (Figs.~\ref{fig:2}\textbf{f,g}) support an additional Nb-derived contribution, providing an electronic window into the underlying effective kagome network beneath the Se-terminated surface.
 
\begin{figure}
\includegraphics[width=1.0\linewidth]{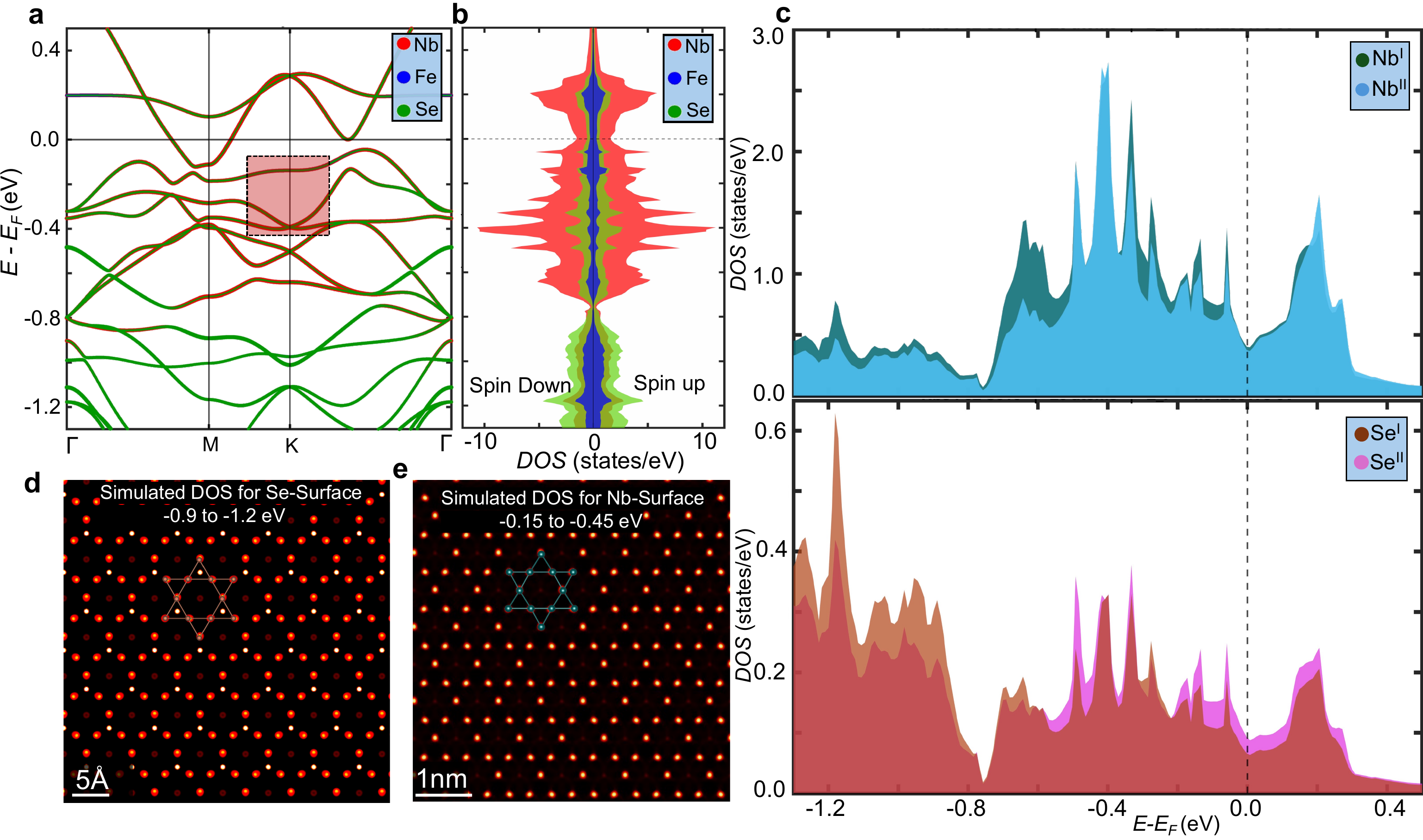}
\caption{\sffamily
\textbf{Electronic structure and signatures of kagome-derived weakly dispersive bands in Fe$_{1/4}$NbSe$_2$.}
\textbf{a} Atom-projected band structure along $\Gamma$--M--K--$\Gamma$, showing Nb (red), Fe (blue), and Se (green) contributions. The shaded region marks the kagome bands near K.
\textbf{b} Atom-projected DOS for Nb, Fe, and Se, with spin-down and spin-up components shown on the left and right, respectively.
\textbf{c} Site-resolved projected DOS for Nb$^{\mathrm{I}}$ (teal) and Nb$^{\mathrm{II}}$ (light blue) in the upper panel and Se$^{\mathrm{I}}$ (brown) and Se$^{\mathrm{II}}$ (magenta) in the lower panel. 
\textbf{d,e} Simulated spatial maps of the energy-integrated local DOS for the Se-terminated surface and the Nb plane, respectively. The integration windows are $-1.2$ to $-0.9\,\mathrm{eV}$ in \textbf{d} and $-0.45$ to $-0.15\,\mathrm{eV}$ in \textbf{e}, relative to $E_{\mathrm{F}}$. Overlaid guides highlight the Se$^{\mathrm{I}}$ and Nb$^{\mathrm{I}}$ kagome networks.
Scale bars: $5\,\text{\AA}$ in \textbf{d} and $1\,\mathrm{nm}$ in \textbf{e}.
}
\label{fig:3}
\end{figure}

Next, we consider the consequences of this reconstruction on the electronic structure. The atom-projected band structure along $\Gamma$--M--K--$\Gamma$ (Fig.~\ref{fig:3}\textbf{a}) reveals weakly dispersive bands and Dirac-like crossings at K, derived from Nb and Se effective kagome layers.  Flat bands and Dirac crossings are the defining band-structure features of a kagome lattice, and their presence indicates kagome-derived electronic states in both the Nb and Se layers. The atom-projected DOS (Fig.~\ref{fig:3}\textbf{b}) shows that the states near $E_{\mathrm{F}}$ carry dominant Nb character with only minimal Fe weight. The Fe $3d$ states are exchange split and located away from the Fermi level, consistent with Fe$^{2+}$ local moments embedded in an itinerant metal whose conduction electrons are predominantly of Nb character, consistent with a possible carrier-mediated RKKY interaction between the Fe moments~\cite{Parkin1980, Ko2011RKKY}. The microscopic origin of these weakly dispersive bands is resolved by the site-projected DOS, normalized per atom for each inequivalent site type in Fig.~\ref{fig:3}\textbf{c}. At the energy of the Nb-derived kagome bands, the site-projected DOS shows that the spectral weight resides predominantly on the Nb$^{\mathrm{I}}$ sites, whereas the weight on Nb$^{\mathrm{II}}$ is suppressed. This suppression results from vertical hybridization between the Nb$^{\mathrm{II}}$ $d$ orbitals and those of the two neighboring Fe atoms along the $c$ axis. Therefore, this suppression supports the formation of an effective kagome network of Nb$^{\mathrm{I}}$ sites. Similarly, a Se-derived weakly dispersive band and Dirac-like crossing between $-1.1$ and $-0.9$~eV are correspondingly carried by the Se$^{\mathrm{I}}$ sites, which occupy the kagome positions of the reconstructed Se layer. To connect these states to real-space observables, we calculated energy-integrated LDOS maps within the Tersoff--Hamann approximation~\cite{TersoffHamann1985}. The integration windows span $-1.2$ to $-0.9$~eV for the Se-derived bands and $-0.45$ to $-0.15$~eV for the Nb-derived bands. The corresponding maps are shown in Figs.~\ref{fig:3}\textbf{d,e}. To a first approximation, these correspond to energy-integrated scanning tunneling spectroscopy (STS) maps. The map for the Nb-derived states window in Fig.~\ref{fig:3}\textbf{e} exhibits kagome contrast from the Nb$^{\mathrm{I}}$ network, in agreement with the site-projected DOS. Similarly, on the Se-terminated surface, the map for the Se-derived states window in Fig.~\ref{fig:3}\textbf{d} exhibits effective kagome contrast from the Se$^{\mathrm{I}}$ sublattice, confirming the kagome reconstruction on the Se surface. This behavior is similar to the real-space imaging of kagome flat-band states created by self-intercalation in Co$_9$Te$_{16}$~\cite{Wu2024Co9Te16}. The coexistence of weakly dispersive bands and Dirac-like states in close energetic proximity therefore places \FeNbx\ within the broader landscape of kagome metals.
 
\subsection*{A-type antiferromagnetic order and altermagnetic symmetry}
 
\begin{figure}
\includegraphics[width=\linewidth]{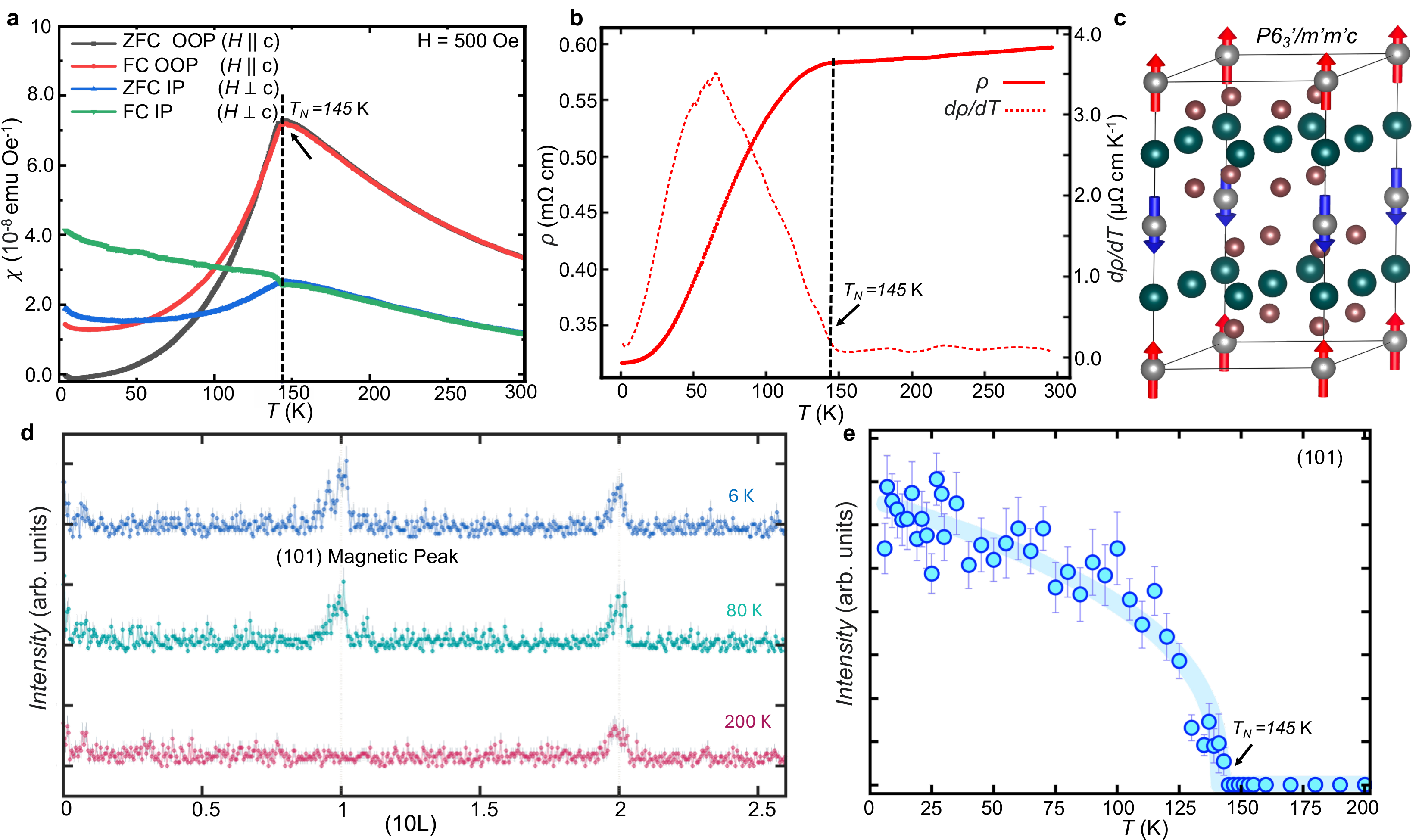}
\caption{\sffamily
\textbf{A-type antiferromagnetic order in Fe$_{1/4}$NbSe$_2$.}
\textbf{a} Temperature-dependent zero-field-cooled (ZFC) and field-cooled (FC) magnetic susceptibility measured at $H=500\,\mathrm{Oe}$ parallel and perpendicular to the $c$ axis, revealing the N\'eel transition at $T_{\mathrm{N}}=145\,\mathrm{K}$.
\textbf{b} Electrical resistivity, $\rho$, and its temperature derivative, $\mathrm{d}\rho/\mathrm{d}T$, with $T_{\mathrm{N}}$ indicated.
\textbf{c} A-type antiferromagnetic structure with magnetic space group $P6_3^{\prime}/m^{\prime}m^{\prime}c$.
\textbf{d} Elastic neutron-diffraction line scans along $(10L)$ at $6$, $80$, and $200\,\mathrm{K}$ (TRIAX, $\lambda=2.36\,\text{\AA}$), showing the magnetic $(101)$ reflection below $T_{\mathrm{N}}$. 
\textbf{e} Temperature dependence of the integrated intensity of the $(101)$ reflection showing the appearance of magnetic intensity below $T_{\mathrm{N}}=145\,\mathrm{K}$.
Additional line scans and $\theta$--$2\theta$ scans are provided in Supplementary Material.
}
\label{fig:4}
\end{figure}

Beyond the kagome physics, \FeNbx\ develops robust long-range magnetic order, which we establish through magnetic susceptibility, transport, and single-crystal neutron diffraction. The magnetic susceptibility shows a sharp cusp at $T_{\mathrm{N}}=145$~K for a field applied along the $c$ axis, followed by a strong suppression of the out-of-plane zero-field-cooled (ZFC) susceptibility upon further cooling as seen in Fig.~\ref{fig:4}\textbf{a}. By contrast, the in-plane signal exhibits only a weak kink at the transition temperature. The pronounced contrast between the out-of-plane ($\chi_{\parallel}$) and in-plane ($\chi_{\perp}$) susceptibilities reveals strong magnetic anisotropy. In particular, the strong suppression of $\chi_{\parallel}$ below $T_{\mathrm{N}}$ is characteristic of a uniaxial antiferromagnet with an easy axis along $c$. For a field parallel to the easy axis, the longitudinal susceptibility $\chi_\parallel$ decreases toward zero on cooling, because the sublattice magnetizations approach saturation and the field can modify them only by thermally exciting spin flips against the exchange and anisotropy energies. For a perpendicular field, the moments instead cant slightly toward the field, so that the transverse susceptibility $\chi_\perp$ remains finite below $T_{\mathrm{N}}$. The observed inequality $\chi_\parallel<\chi_\perp$ deep in the ordered state is therefore consistent with the $c$-axis being the magnetic easy axis. Below $T_{\mathrm{N}}$ in Fig.~\ref{fig:4}\textbf{a}, we see a bifurcation between the ZFC and field-cooled (FC) curves, which is more pronounced for the in-plane field. Because the degenerate domain configurations of a compensated antiferromagnet can be unequally populated during field cooling via small uncompensated moments at domain walls or near Fe vacancies, this bifurcation likely originates from AFM domain pinning. A Curie--Weiss fit to the FC susceptibility for $H\parallel c$ above 170~K yields an effective moment $\mu_{\mathrm{eff}}=4.70~\mu_B$ per Fe, close to the spin-only value $g\sqrt{S(S+1)}\,\mu_B=4.90~\mu_B$ for high-spin Fe$^{2+}$ ($S=2$). This agreement is consistent with well-defined local moments associated with high-spin Fe$^{2+}$ ions. In our transport measurement in Fig.~\ref{fig:4}\textbf{b}, the resistivity remains metallic at all temperatures and changes slope at $T_{\mathrm{N}}$, resolved as a sharp anomaly in the $\mathrm{d}\rho/\mathrm{d}T$ curve. Above $T_{\mathrm{N}}$, conduction electrons scatter from thermally disordered Fe moments, producing a spin-disorder contribution that is nearly temperature independent in the paramagnetic phase. Below $T_{\mathrm{N}}$, this scattering progressively freezes out as the moments order, so the resistivity decreases more rapidly on cooling. The coincidence of this anomaly with the susceptibility cusp suggests that the Nb-derived conduction electrons are coupled to the Fe moments, the same coupling that mediates the RKKY interaction.
 
 Furthermore, we performed single-crystal neutron diffraction to provide a microscopic determination of the magnetic structure. Elastic scans along $(10L)$ in the $(H0L)$ scattering plane (Fig.~\ref{fig:4}\textbf{d}) show that a magnetic reflection develops at $(101)$ below $T_{\mathrm{N}}$. This peak is absent within our sensitivity in the paramagnetic phase at 200~K. However, it is clearly resolved at 80~K, and further enhanced at 6~K. In the $2\times2$ supercell, the $(101)$ reflection corresponds to the half-integer position $(\tfrac{1}{2}\,0\,1)$ of the NbSe$_2$ subcell, where the host lattice contributes negligible nuclear intensity. Since Fe atoms on the $2a$ Wyckoff site give no nuclear contribution at odd $L$, the intensity that develops at $(101)$ below $T_{\mathrm{N}}$ is attributed to magnetic ordering. Its integrated intensity grows in an order-parameter-like fashion below $T_{\mathrm{N}}$ (Fig.~\ref{fig:4}\textbf{e}), with an onset coinciding with the susceptibility and transport anomalies. No additional reflections are observed at half-integer positions of the $2\times2$ supercell (see Supplementary Material), consistent with a magnetic propagation vector of $\mathbf{k}=(0,0,0)$ and a spin arrangement that repeats within the crystallographic unit cell. The magnetic diffraction pattern constrains both the interlayer stacking and the moment direction. For Fe moments at $(0,0,0)$ and $(0,0,\tfrac{1}{2})$, parallel and antiparallel stacking yield magnetic scattering at even and odd $L$, respectively. The observed odd-$L$ magnetic reflections and absence of even-$L$ magnetic intensity support A-type AFM order, with FM Fe planes stacked antiferromagnetically along $c$. The moment direction is further constrained by the absence of the nuclear-forbidden $(001)$ reflection down to 6~K (see Supplementary Material), which would acquire magnetic intensity for in-plane moments. This supports moments aligned along $c$, consistent with the easy-axis susceptibility measurements.
 
To identify the magnetic symmetries compatible with the observed order, we used the \textsc{k-subgroupsmag} tool of the Bilbao Crystallographic Server~\cite{Bilbao-ksubgroupsmag} to enumerate the maximal magnetic subgroups of $P6_3/mmc$ for the magnetic propagation vector $\mathbf{k}=(0,0,0)$. Among the candidate magnetic subgroups, $P6_3/mm'c'$ allows FM alignment of the Fe moments along $c$, inconsistent with the observed odd-$L$ magnetic reflections. The type-III MSG \MSG\ instead supports an A-type AFM structure with antiparallel $c$-axis moments on the Fe layers at $z=0$ and $z=\tfrac{1}{2}$. The resulting A-type AFM structure is shown in Fig.~\ref{fig:4}\textbf{c}. Least-squares refinement of the integrated intensities of magnetic reflections in \textsc{FullProf}~\cite{RodriguezCarvajal2025FullProf} yields an ordered moment of $\mathbf{m}=(0,0,3.4(2))~\mu_B$ per Fe at the $2a$ Wyckoff site, with a refinement agreement factor of $R_F=4.34\%$. This ordered moment is close to the value $gS\,\mu_B=4~\mu_B$ expected for $S=2$, indicating that the Fe moments remain largely localized. Because the Fe $3d$ states lie away from $E_{\mathrm{F}}$ and do not form an itinerant band crossing it (Fig.~\ref{fig:3}\textbf{b}), the moment is only modestly reduced. This reduction likely arises from Fe~$3d$--Se~$4p$ hybridization within the FeSe$_6$ octahedra, which transfers part of the spin density onto the Se ligands. The refined magnetic structure in Fig.~\ref{fig:4}\textbf{c} satisfies the symmetry conditions for altermagnetism. In the A-type AFM arrangement, the two opposite-spin Fe sublayers occupy successive vdW gaps. The 2H stacking of the host lattice rotates the Se coordination between adjacent gaps, giving the FeSe$_6$ octahedra opposite orientations, such that neither lattice translation nor inversion maps one sublayer onto the other. Instead, they are exchanged by the operations that carry a $c/2$ translation, namely the sixfold screw $C_{6z}t$, the mirror $M_z$, and the $c$ glides. In the spin-space-group framework valid without SOC, these symmetry operations combine with a $\pi$ spin rotation to keep the magnetization fully compensated while allowing momentum-dependent spin splitting away from symmetry-invariant nodal planes. The ordered magnetic state is therefore described by the spin space group $P^{-1}6_3/^{-1}m^{1}m^{-1}c^{\infty m}1$ in which every spatial operation that exchanges the two sublayers also reverses the spins~\cite{devita2026robustspinsplittingfermiology, Chen-Liu-EnumerationRepresentationTheory-2024, Cheong2025AltermagnetismClassification}. Therefore, our neutron-refined magnetic structure and its symmetry analysis establish the conditions required for $g$-wave altermagnetism in \FeNbx.

\subsection*{Altermagnetic electronic structure}
 
\begin{figure}
\includegraphics[width=1\linewidth]{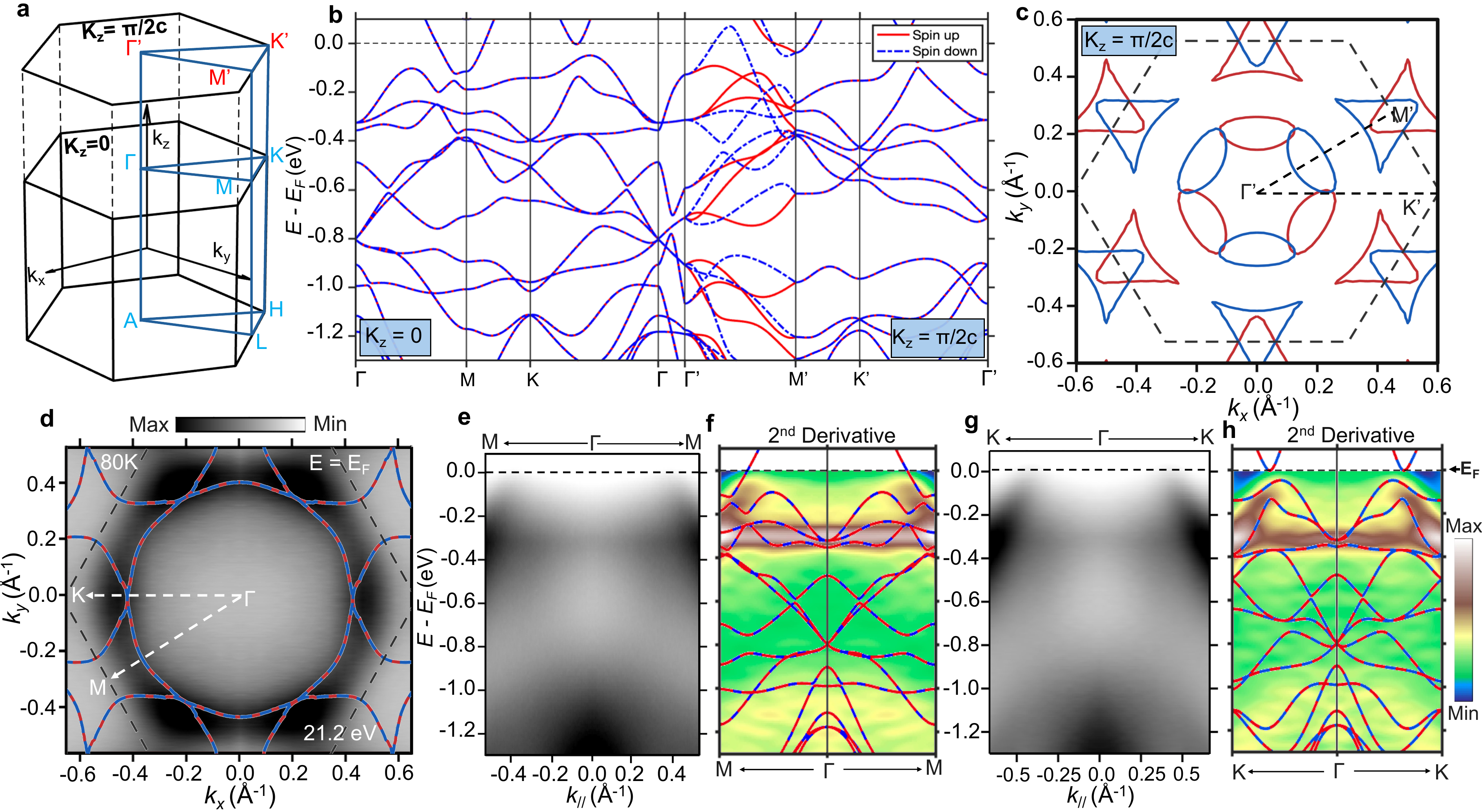}
\caption{\sffamily
\textbf{Altermagnetic electronic structure without SOC and comparison with ARPES in Fe$_{1/4}$NbSe$_2$.}
\textbf{a} Schematic of the three-dimensional hexagonal Brillouin zone, indicating the symmetry paths used for the band-structure calculations in the $k_z=0$ and $k_z=\pi/2c$ planes.
\textbf{b} Spin-resolved band structures along $\Gamma$--M--K--$\Gamma$ at $k_z=0$ (left) and $\Gamma^{\prime}$--M$^{\prime}$--K$^{\prime}$--$\Gamma^{\prime}$ at $k_z=\pi/2c$ (right), showing spin degeneracy in the nodal plane and momentum-dependent spin splitting away from it.
\textbf{c} Calculated spin-resolved Fermi surface contour at $k_z=\pi/2c$.
\textbf{d} ARPES constant-energy map at $E_{\mathrm{F}}$ with calculated Fermi surface contour at $k_z=0$ overlaid. Arrows indicate the $\Gamma$--K and $\Gamma$--M directions.
\textbf{e,g} ARPES spectra along M--$\Gamma$--M and K--$\Gamma$--K, respectively.
\textbf{f,h} Second-derivative representation of \textbf{e,g}, with calculated bands at $k_z=0$ overlaid, respectively. Red and blue denote spin-up and spin-down channels in \textbf{b,c,d,f,h}.
}
\label{fig:5}
\end{figure}

To characterize the altermagnetic electronic structure, we performed DFT calculations and compared them with our photoemission measurements in Fig.~\ref{fig:5}. We first determined the magnetic ground state by comparing the total energies of the A-type AFM and FM configurations. The A-type AFM state is lower in energy, in agreement with the magnetic structure determined by neutron diffraction (see Supplementary Fig.~S8). However, without an on-site Coulomb interaction on the localized Fe $3d$ shell, the calculated Fe moment falls well below the refined ordered moment. We therefore include an on-site Hubbard interaction within the Dudarev generalized gradient approximation (GGA)$+U$ approach~\cite{Dudarev1998} and fix $U_{\mathrm{eff}}=3.8$~eV, which gives a calculated moment of $3.387~\mu_B$/Fe, in close agreement with the ordered moment of $3.4(2)~\mu_B$ refined from neutron diffraction. The electronic structure results in Fig.~\ref{fig:5} are therefore calculated using this value and without SOC. Importantly, the A-type AFM configuration is already the ground state at $U_{\mathrm{eff}}=0$, and its stability relative to the FM configuration grows with increasing $U_{\mathrm{eff}}$ (see Supplementary Fig.~S8). The magnetic ground state, and hence the altermagnetic classification, is therefore robust against the correlation effect. The spin-group symmetry identified above constrains where this nonrelativistic spin splitting can occur. In the nonrelativistic limit, the spin-group operation $[C_2\parallel M_z]$ leaves every momentum in the $k_z=0$ plane invariant while reversing the spin, enforcing spin degeneracy throughout this plane, and likewise on the zone-boundary plane $k_z=\pi/c$. The calculated bands along the $\Gamma$--M--K--$\Gamma$ path in the $k_z=0$ plane (Fig.~\ref{fig:5}\textbf{a}) therefore remain spin degenerate in Fig.~\ref{fig:5}\textbf{b}. Away from this nodal plane, $M_z$ no longer leaves individual momenta invariant, allowing the two spin channels to separate. Sublattice-exchanging vertical symmetries enforce three additional nodal planes containing the $k_z$ axis, so the splitting vanishes along $\Gamma$--K at all $k_z$ but is allowed along $\Gamma'$--M$'$. Therefore, at $k_z=\pi/2c$, pronounced splitting can be seen along $\Gamma'$--M$'$ in Fig.~\ref{fig:5}\textbf{b}, with a sign reversal under sixfold rotation $C_6$ or reversal of $k_z$. Together with the $k_z=0$ plane, these four nodal planes define the $g$-wave symmetry of altermagnetism. Along $\Gamma'$--M$'$ at $k_z=\pi/2c$, the calculated spin splitting is close to $200$~meV. The splitting is also evident in the Fermi contours at $k_z=\pi/2c$ (Fig.~\ref{fig:5}\textbf{c}), whereas the opposite-spin contours coincide at $k_z=0$ (Fig.~\ref{fig:5}\textbf{d}). The three-dimensional Fermi surface further shows opposite-spin channels related by crystal rotations (see Supplementary Fig.~S13). These calculations establish a spin-split electronic structure compatible with zero net magnetization, the defining hallmark of altermagnetic order~\cite{Smejkal-Jungwirth-ConventionalFerromagnetismAntiferromagnetism-2022, Jungwirth-Smejkal-AltermagnetismUnconventionalSpinordered-2025}.

We further performed ARPES measurements on cleaved single crystals at 80~K, below $T_{\mathrm{N}}$. The photoemission measurements here used a single photon energy of 21.2~eV (He-I$\alpha$). The measured Fermi-level intensity map closely resembles the calculated $k_z=0$ Fermi surface, which exhibits a sixfold pattern (Fig.~\ref{fig:5}\textbf{d}). The central hole pocket centered at $\Gamma$ is consistent with the calculated contour. The photoemission intensity is higher along $\Gamma$--K than along $\Gamma$--M, with maxima between the $\Gamma$-centered pocket and K. This is consistent with the calculated contours. Along $\Gamma$--K, the $\Gamma$- and K-centered pockets nearly touch, so that multiple bands contribute near $E_{\mathrm{F}}$, whereas only a single contour is crossed along $\Gamma$--M. Thus, the enhanced photoemission intensity close to K can be attributed to the contributions from multiple bands. However, the hole pocket centered at K, predicted by the calculations, is not clearly resolved at the zone boundary in the measured Fermi surface, likely due to photoemission matrix element effects. According to the DFT calculations, the $\Gamma$-centered pocket primarily originates from Nb-$d_{z^2}$ orbitals, whereas the K-centered pocket mainly derives from Nb-$d_{x^{2}-y^{2}}$ orbitals (see Supplementary Material). Along M--$\Gamma$--M, the spectra resolve the dominant hole-like bands near $E_{\mathrm{F}}$ in Fig.~\ref{fig:5}\textbf{e}. This feature becomes clearer in the second-derivative spectrum in Fig.~\ref{fig:5}\textbf{f}. The overlaid bands for the altermagnetic state at $k_z=0$ reproduce the principal dispersions in momentum and energy as seen in Fig.~\ref{fig:5}\textbf{f}. A similar correspondence is observed along K--$\Gamma$--K in Fig.~\ref{fig:5}\textbf{g,h}. We note that spin-integrated spectra superimpose both spin channels, so any splitting away from the nodal planes would appear only as band broadening or doubling without spin assignment. The observed agreement qualitatively supports the calculated electronic structure of the A-type AFM state. To further establish the altermagnetic spin splitting, photon-energy-dependent ARPES measurements to access different $k_z$ values, combined with spin-resolved measurements along the $\Gamma'$–M$'$ direction, are warranted. Along the $\Gamma'$–M$'$ direction, the predicted spin splitting is largest and reverses sign between adjacent sectors as shown in Fig.~\ref{fig:5}\textbf{c}.

In summary, we demonstrate that ordered magnetic intercalation provides an effective means of modulating the electronic structure and inducing altermagnetic ordering in the layered TMD Fe$_{1/4}$NbSe$_2$. The Fe intercalants form a $2\times2$ superstructure that reconstructs the host TMD sublattice into effective kagome networks. Bias-dependent STM imaging, supported by simulated images and site-resolved electronic-structure calculations, connects these networks to distinct surface contrast and kagome-derived weakly dispersive bands and Dirac-like crossings. Magnetic susceptibility, transport, and single-crystal neutron diffraction establish A-type AFM order below $T_{\mathrm{N}}=145$~K, with a magnetic structure described by the MSG \MSG. DFT calculations confirm the altermagnetic ground state and reveal momentum-dependent nonrelativistic spin splitting consistent with the underlying altermagnetic symmetry. Meanwhile, our ARPES measurements resolve hole-like bands that are qualitatively consistent with the calculated band dispersions. Together, these results identify Fe$_{1/4}$NbSe$_2$ as a promising platform where intercalant-induced kagome states coexist with altermagnetism. This combination opens a unique route to spintronic functionality in magnetically intercalated layered vdW materials.
 
\section*{Methods}
 
\subsection*{Growth of \texorpdfstring{\FeNbx}{Fe1/4NbSe2}~Crystals}

Single crystals of Fe$_{1/4}$NbSe$_2$ were grown by the CVT method using a three-zone furnace. The polycrystalline precursor was prepared by mixing high-purity elemental powders of Fe (99.99\%), Nb (99.9\%), and Se (99.999\%) in a stoichiometric molar ratio of $1{:}4{:}8$. The mixture was sealed in an evacuated quartz ampoule and heated to 800~$^\circ$C at a rate of 1~$^\circ$C/min, maintained at this temperature for 24~h, and subsequently cooled to room temperature at the same rate. The resulting precursor was ground into a fine powder. Approximately 1~g of the precursor was used for crystal growth, with iodine serving as the transport agent at a loading of approximately 3~mg/cm$^3$. The growth was carried out in an evacuated quartz ampoule approximately 25~cm in length with an inner diameter of 1~cm. The three-zone furnace was configured with a temperature profile of 925, 700, and 825~$^\circ$C, corresponding to the source zone, crystal growth zone, and secondary hot zone, respectively. The center-to-center distance between adjacent temperature zones was approximately 20~cm. The growth temperatures were maintained for approximately one month, after which the furnace was cooled to room temperature at a rate of 1~$^\circ$C/min.
 
\subsection*{Single-crystal X-ray Diffraction (SC-XRD)}

SC-XRD data were collected on a Bruker D8 Venture diffractometer equipped with a Photon II charge-integrating pixel array detector using Mo~K$\alpha$ radiation from a microfocus source. A small fragment of an Fe$_{1/4}$NbSe$_2$ ingot was scraped off using a steel blade and mounted on a polyimide sample loop using silicone grease. The sample was held at 300~K under a stream of N$_2$ gas using an Oxford Cryostream 800 cryostat. A hemisphere of unique data was measured using $0.5^\circ$ scans about the $\omega$ and $\phi$ axes. Unit cell determination, data collection, data reduction, simulation of precession images, absorption correction and scaling, and space-group determination were performed using the APEX4 software suite~\cite{Bruker2022APEX4}. The crystal structure was solved by an iterative dual space method as implemented in SHELXT~\cite{Sheldrick2015SHELXT}, and all atoms were refined anisotropically by full matrix least squares refinement against $F^2$ using SHELXL, with an additional parameter for secondary extinction. Olex2 was used as a graphical interface for model building and structure visualization.

\subsection*{Transmission Electron Microscopy (TEM)}
TEM specimens were prepared from Fe$_{1/4}$NbSe$_2$ bulk crystals using a ThermoFisher Helios Hydra plasma-focused ion beam (PFIB)/scanning electron microscope (SEM). Focused ion beam (FIB) cross-section lift-out was used to prepare a sample in the cross-sectional (side-view) geometry. The PFIB cross-section was initially cut using a Xe$^+$ ion beam operated at an accelerating voltage of 30~kV. Following lift-out and attachment to a Cu TEM lift-out grid (Ted Pella), the ion source was switched to Ar$^+$ for subsequent thinning. The specimen was progressively thinned using lower ion beam currents and accelerating voltages, with final thinning performed at 5~kV. Scanning/Transmission Electron Microscope (S/TEM) characterization was carried out at 80~K using a probe aberration-corrected ThermoFisher Spectra 300 microscope with STEM imaging performed at an accelerating voltage of 300~kV.
 
\subsection*{Scanning Tunneling Microscopy (STM)}
STM measurements were performed using a SCIENTA OMICRON LT Nanoprobe STM at 4.7~K under ultrahigh vacuum (base pressure $<5\times10^{-10}$~mbar). Crystals were cleaved \textit{in situ} to expose pristine $(001)$ surfaces. Topographic images were acquired using Platinum-Iridium tips, with bias voltages referenced to the sample.

\subsection*{Magnetic Susceptibility and Transport}
 Magnetic measurements were performed using a Quantum Design Magnetic Property Measurement System (MPMS3) at the Center for Nanophase Materials Sciences (CNMS) at Oak Ridge National Laboratory. The FC and ZFC measurements were carried out over the temperature range of 2--300 K. 

 Electrical resistance was measured using the standard four-probe method. Gold wires were placed using conductive paste with a typical contact resistance of the order of 1 Ohm. A commercial lock-in amplifier was used to determine resistance with a fixed excitation current of 3.16 mA in a commercial cryostat with a temperature range between 1.5 K and 300 K.

\subsection*{Single-crystal Neutron Diffraction}
Single-crystal neutron diffraction was carried out on the thermal triple-axis spectrometer TRIAX at the University of Missouri Research Reactor (MURR). An incident energy of 14.7~meV ($\lambda=2.36$~\AA) was selected with a pyrolytic graphite PG(002) monochromator, and a PG analyzer was used to reduce the background. PG filters placed before the monochromator and between the sample and the analyzer suppressed higher-order wavelength contamination. Collimations of 60$'$--60$'$--40$'$--40$'$ were used before the monochromator, between the monochromator and the sample, between the sample and the analyzer, and between the analyzer and the detector, respectively. A single crystal mounted on an aluminum disc was attached to the cold tip of a closed-cycle refrigerator (ARS; base temperature 6~K) on a two-axis goniometer and aligned in the $(H0L)$ scattering plane. Elastic line scans along high-symmetry directions and $\theta$--$2\theta$ scans through selected reflections were collected at 6, 80, and 200~K, with counting times of 1--2~min per point for weak reflections and 0.5~min per point for strong reflections; the temperature dependence of the $(101)$ reflection was followed with $\theta$--$2\theta$ scans. The refined lattice parameters at 6~K (below the magnetic ordering) and 200 K (in the paramagnetic phase) during the alignment in the $(H0L)$ scattering plane are provided in Supplementary Material. Candidate magnetic structures were derived for $\mathbf{k} = (0,0,0)$ using \textsc{k-subgroupsmag}~\cite{Bilbao-ksubgroupsmag}, and refinement of the magnetic moment of Fe from the integrated intensities of the magnetic reflections was carried out by using a least-squares method implemented in the program suite \textsc{FullProf}~\cite{ RodriguezCarvajal2025FullProf}.

\subsection*{First-principles Calculations}
DFT calculations were performed with the Vienna \textit{ab initio} Simulation Package (VASP) using the projector-augmented-wave method and the Perdew--Burke--Ernzerhof GGA. A plane-wave cutoff of 450~eV and a $9\times9\times4$ Monkhorst--Pack $k$-mesh were used. Starting from the experimental crystal structure, the lattice parameters and internal atomic coordinates were fully relaxed for competing magnetic configurations until the residual forces were below $0.001$~eV/\AA, with an electronic energy convergence criterion of $10^{-8}$~eV. On-site correlations on the Fe $3d$ shell were treated within the GGA$+U$ framework using the Dudarev approach~\cite{Dudarev1998}. $U_{\mathrm{eff}}=3.8$~eV was chosen so that the calculated Fe moment ($3.387~\mu_B$) is in close agreement with the ordered moments refined from neutron diffraction ($3.4(2)~\mu_B$). Simulated STM topographs of the Se-terminated surface (Figs.~\ref{fig:2}\textbf{c,g}) were obtained within the Tersoff--Hamann approximation~\cite{TersoffHamann1985} from the LDOS integrated between $E_{\mathrm{F}}$ and $E_{\mathrm{F}}+eV_{\mathrm{bias}}$ and LDOS maps in Figs.~\ref{fig:3}\textbf{d,e} were obtained by integrating the LDOS over the energy windows given in the text. Fermi surfaces were calculated from Wannier-interpolated bands using tight-binding Hamiltonians constructed with Wannier90. 
 
\subsection*{Angle-resolved Photoemission Spectroscopy (ARPES)}
ARPES measurements were performed at 80~K using a SPECS PHOIBOS-150 hemispherical electron analyzer and a helium discharge lamp providing He-I$\alpha$ radiation ($h\nu=21.2$~eV), with an energy resolution of 40~meV. Samples were cleaved \textit{in situ} under a base pressure below $5\times10^{-10}$~mbar. Constant-energy maps were acquired by rotating the sample about the polar axis.

\section*{Data availability}
All data needed to evaluate the conclusions in the paper are available within the article.
 
\section*{Acknowledgements}
The work at the University of Missouri, including sample preparation, XRD, DFT, and ARPES, was primarily supported by the U.S. Department of Energy, Office of Science, Office of Basic Energy Sciences, Division of Materials Science and Engineering, under Grant No. DE-SC0024294. Y.S.H. acknowledges partial support from the National Science Foundation (NSF) under Grant No. NSF MRI 2407920. The low-temperature STM and magnetization measurements were conducted at the Center for Nanophase Materials Sciences (CNMS), which is a U.S. Department of Energy, Office of Science User Facility. The calculations were carried out using the high-performance computing resources maintained by Research Support Services at the University of Missouri, Columbia, MO (DOI: 10.32469/10355/97710).
 
\section*{Author Information}
Correspondence and requests for materials should be addressed to biang@missouri.edu.

\section*{Ethics declarations}
\subsection*{Competing interests}
The authors declare no competing interests.

\newpage
\bibliographystyle{naturemag}
\bibliography{arXiv}

@article{GADTOULA2026102238,
title = {Symmetry-enforced {Dirac} fermions and structural metastability in pentagonal monolayers of transition-metal ditellurides},
journal = {Mater. Today Phys.},
volume = {68},
pages = {102238},
year = {2026},
issn = {2542-5293},
doi = {10.1016/j.mtphys.2026.102238},
author = {Manoj Gadtoula and Clayton Conner and Avinash Sah and Ronghao Luo and Guang Bian}
}

@article{Manzeli-TMDsReview-2017,
  author  = {Manzeli, Sajedeh and Ovchinnikov, Dmitry and Pasquier, Diego and Yazyev, Oleg V. and Kis, Andras},
  title   = {{2D} transition metal dichalcogenides},
  journal = {Nat. Rev. Mater.},
  volume  = {2},
  number  = {8},
  pages   = {17033},
  year    = {2017},
  doi     = {10.1038/natrevmats.2017.33}
}

@article{Hwang-CDW-TMDs-2024,
  author  = {Hwang, Jinwoong and Ruan, Wei and Chen, Yi and
             Tang, Shujie and Crommie, Michael F. and
             Shen, Zhi-Xun and Mo, Sung-Kwan},
  title   = {Charge density waves in two-dimensional transition metal dichalcogenides},
  journal = {Rep. Prog. Phys.},
  volume  = {87},
  number  = {4},
  pages   = {044502},
  year    = {2024},
  doi     = {10.1088/1361-6633/ad36d3}
}

@article{Rossnagel-CDWTMDs-2011,
  author  = {Rossnagel, K.},
  title   = {On the origin of charge-density waves in select layered transition-metal dichalcogenides},
  journal = {J. Phys.: Condens. Matter},
  volume  = {23},
  number  = {21},
  pages   = {213001},
  year    = {2011},
  doi     = {10.1088/0953-8984/23/21/213001}
}

@article{Xi-Cao-IsingSCNbSe2-2016,
  author  = {Xi, Xiaoxiang and Wang, Zefang and Zhao, Weiwei and Park, Ju-Hyun and Law, Kam Tuen and Berger, Helmuth and Forr{\'o}, L{\'a}szl{\'o} and Shan, Jie and Mak, Kin Fai},
  title   = {Ising pairing in superconducting {NbSe}$_2$ atomic layers},
  journal = {Nat. Phys.},
  volume  = {12},
  number  = {2},
  pages   = {139--143},
  year    = {2016},
  doi     = {10.1038/nphys3538}
}

@article{Kushwaha2025CrTeMonolayers,
  author  = {Kushwaha, Naina and Armitage, Olivia and Edwards, Brendan and Trzaska, Liam and Rigden, Jennifer and Bencok, Peter and Biswas, Deepnarayan and Lee, Tien-Lin and Sanders, Charlotte and van der Laan, Gerrit and Wahl, Peter and King, Phil D. C. and Rajan, Akhil},
  title   = {From ferromagnetic semiconductor to antiferromagnetic metal in epitaxial {Cr$_x$Te$_y$} monolayers},
  journal = {npj Quantum Mater.},
  volume  = {10},
  number  = {1},
  pages   = {50},
  year    = {2025},
  doi     = {10.1038/s41535-025-00772-5}
}

@article{FriendYoffe1987,
  author  = {Friend, R. H. and Yoffe, A. D.},
  title   = {Electronic properties of intercalation complexes of the transition metal dichalcogenides},
  journal = {Adv. Phys.},
  volume  = {36},
  number  = {1},
  pages   = {1--94},
  year    = {1987},
  publisher = {Taylor \& Francis},
  doi     = {10.1080/00018738700101951}
}

@article{Parkin1980,
author = {S. S. P. Parkin and R. H. Friend},
title = {3d transition-metal intercalates of the niobium and tantalum dichalcogenides. {I. Magnetic properties}},
journal = {Philos. Mag. B},
volume = {41},
number = {1},
pages = {65--93},
year = {1980},
publisher = {Taylor \& Francis},
doi = {10.1080/13642818008245370}
}

@article{Yang2024,
  author  = {Yang, Ruijie and Mei, Liang and Lin, Zhaoyang and
             Fan, Yingying and Lim, Jongwoo and Guo, Jinghua and
             Liu, Yijin and Shin, Hyeon Suk and Voiry, Damien and
             Lu, Qingye and Li, Ju and Zeng, Zhiyuan},
  title   = {Intercalation in {2D} materials and in situ studies},
  journal = {Nat. Rev. Chem.},
  year    = {2024},
  volume  = {8},
  number  = {6},
  pages   = {410--432},
  doi     = {10.1038/s41570-024-00605-2}
}

@article{Conner2025CrTe2,
  author  = {Conner, Clayton and Sarikhani, Ali and Volz, Theo and Pollard, Mathew and Vaninger, Mitchel and He, Xiaoqing and Kelley, Steven and Cook, Jacob and Sah, Avinash and Clark, John and Lucker, Hunter and Zhang, Cheng and Miceli, Paul and Hor, Yew San and Zhang, Xiaoqian and Bian, Guang},
  title   = {Emergent spin fluctuation and structural metastability in self-intercalated {Cr$_{1+x}$Te$_2$} compounds},
  journal = {Adv. Electron. Mater.},
  volume  = {12},
  number  = {13},
  pages   = {e00599},
  year    = {2026},
  doi     = {10.1002/aelm.202500599}
}

@misc{conner2026complexmagneticphasesunconventional,
      title={Complex Magnetic Phases and Unconventional Skyrmion Thermodynamics in Magnetically Intercalated {Cr$_{1+x}$Te$_2$} Compounds}, 
      author={Clayton Conner and Santosh Karki Chhetri and Avinash Sah and Manoj Gadtoula and Dilan M. Gamachchi and Indeewari M. Karunarathne and Steven Kelley and Andrew C. Meng and Jacob Cook and Cheng Zhang and Jin Hu and Yue Li and Hoyeon Jeon and An-Ping Li and Zheng Gai and Guang Bian},
      year={2026},
      note = {arXiv:2610.00877},
      url={https://arxiv.org/abs/2610.00877}, 
}

@article{Sah2026Altermagnetism,
  author  = {Sah, Avinash and Lim, Ting Yong and Conner, Clayton and Chakraborty, Amarnath and Vignale, Giovanni and Chang, Tay-Rong and Sukhachov, Pavlo and Bian, Guang},
  title   = {Altermagnetism, kagome flat band, and {Weyl} fermion states in magnetically intercalated transition metal dichalcogenides},
  journal = {npj Quantum Mater.},
  volume  = {11},
  pages   = {63},
  year    = {2026},
  doi     = {10.1038/s41535-026-00885-5},
}

@article{PhysRevB.107.184429,
  author  = {Hatanaka, Tatsuto and Nomoto, Takuya and Arita, Ryotaro},
  title   = {Magnetic interactions in intercalated transition metal dichalcogenides: A study based on \textit{ab initio} model construction},
  journal = {Phys. Rev. B},
  volume  = {107},
  number  = {18},
  pages   = {184429},
  year    = {2023},
  doi     = {10.1103/PhysRevB.107.184429}
}

@article{Kouarta2019,
  author  = {Kouarta, Hemza and Zanat, Kamel and Belkhir, Hafid},
  title   = {Magnetic behavior of superconductor {2H-NbSe$_2$} intercalated with iron: First principle study},
  journal = {J. Supercond. Nov. Magn.},
  volume  = {32},
  pages   = {805--819},
  year    = {2019},
  doi     = {10.1007/s10948-018-4742-4}
}

@article{Lawrence2023Fe14NbS2,
  author  = {Lawrence, Erick A. and Huai, Xudong and Kim, Dongwook and Avdeev, Maxim and Chen, Yu and Skorupskii, Grigorii and Miura, Akira and Ferrenti, Austin and Waibel, Moritz and Kawaguchi, Shogo and Ng, Nicholas and Kaman, Bobby and Cai, Zijian and Schoop, Leslie and Kushwaha, Satya and Liu, Feng and Tran, Thao T. and Ji, Huiwen},
  title   = {Fe site order and magnetic properties of {Fe$_{1/4}$NbS$_2$}},
  journal = {Inorg. Chem.},
  volume  = {62},
  number  = {44},
  pages   = {18179--18188},
  year    = {2023},
  doi     = {10.1021/acs.inorgchem.3c02652}
}

@article{Xie2022JACS,
  author  = {Xie, Lilia S. and Husremovi{\'c}, Samra and Gonzalez, Oscar and Craig, Isaac M. and Bediako, D. Kwabena},
  title   = {Structure and magnetism of iron- and chromium-intercalated niobium and tantalum disulfides},
  journal = {J. Am. Chem. Soc.},
  volume  = {144},
  number  = {22},
  pages   = {9525--9542},
  year    = {2022},
  doi     = {10.1021/jacs.1c12975}
}

@article{Ko2011RKKY,
  author  = {Ko, K.-T. and Kim, Kyoo and Kim, Sung Baek and Kim, H.-D. and Kim, J.-Y. and Min, B. I. and Park, J.-H. and Chang, F.-H. and Lin, H.-J. and Tanaka, A. and Cheong, S.-W.},
  title   = {{RKKY} ferromagnetism with {Ising}-like spin states in intercalated {Fe$_{1/4}$TaS$_2$}},
  journal = {Phys. Rev. Lett.},
  volume  = {107},
  number  = {24},
  pages   = {247201},
  year    = {2011},
  doi     = {10.1103/PhysRevLett.107.247201}
}

@article{Nair2020,
  author  = {Nair, Nityan L. and Maniv, Eran and John, Caolan and Doyle, Spencer and Orenstein, J. and Analytis, James G.},
  title   = {Electrical switching in a magnetically intercalated transition metal dichalcogenide},
  journal = {Nat. Mater.},
  volume  = {19},
  number  = {2},
  pages   = {153--157},
  year    = {2020},
  doi     = {10.1038/s41563-019-0518-x}
}

@article{Maniv2021,
  author  = {Maniv, Eran and Murphy, Ryan A. and Haley, Shannon C. and Doyle, Spencer and John, Caolan and Maniv, Ariel and Ramakrishna, Sanath K. and Tang, Yun-Long and Ercius, Peter and Ramesh, Ramamoorthy and Reyes, Arneil P. and Long, Jeffrey R. and Analytis, James G.},
  title   = {Exchange bias due to coupling between coexisting antiferromagnetic and spin-glass orders},
  journal = {Nat. Phys.},
  volume  = {17},
  number  = {4},
  pages   = {525--530},
  year    = {2021},
  doi     = {10.1038/s41567-020-01123-w}
}

@article{PhysRevB.110.144420,
  author  = {Mandujano, H. Cein and Salas, Gicela Saucedo and Li, Tianyu and Zavalij, Peter Y. and Manj{\'o}n-Sanz, Alicia and Butch, Nicholas P. and Rodriguez, Efrain E.},
  title   = {Itinerant {A}-type antiferromagnetic order in {Co$_{1/4}$TaSe$_2$}},
  journal = {Phys. Rev. B},
  volume  = {110},
  number  = {14},
  pages   = {144420},
  year    = {2024},
  doi     = {10.1103/PhysRevB.110.144420}
}

@article{Mandujano2025_JACS147_44926,
  author  = {Mandujano, H. Cein and Sheoran, Sajjan and Zhang, Yuanpeng and Li, Tianyu and Hong, Stephanie J. and Dev, Pratibha and Rodriguez, Efrain E.},
  title   = {Evolution of altermagnetism to spin density waves in {Co$_x$NbSe$_2$}},
  journal = {J. Am. Chem. Soc.},
  volume  = {147},
  number  = {49},
  pages   = {44926--44940},
  year    = {2025},
  doi     = {10.1021/jacs.5c13085}
}

@article{Sprague2026,
  author  = {Sprague, Milo and Mondal, Mazharul Islam and
             Sakhya, Anup Pradhan and Regmi, Resham Babu and
             Sadhukhan, Surasree and Kumay, Arun K. and
             Sheokand, Himanshu and Mazin, Igor I. and
             Ghimire, Nirmal J. and Neupane, Madhab},
  title   = {Observation of Altermagnetic Spin-Splitting in an
             Intercalated Transition Metal Dichalcogenide},
  journal = {Nat. Commun.},
  year    = {2026},
  volume  = {17},
  number  = {1},
  pages   = {9935},
  doi     = {10.1038/s41467-026-76784-x}
}

@article{regmi1,
  author  = {Regmi, Resham Babu and Bhandari, Hari and Thapa, Bishal and Hao, Yiqing and Sharma, Nileema and McKenzie, James and Chen, Xinglong and Nayak, Abhijeet and El Gazzah, Mohamed and M{\'a}rkus, Bence G. and Forr{\'o}, L{\'a}szl{\'o} and Liu, Xiaolong and Cao, Huibo and Mitchell, J. F. and Mazin, Igor I. and Ghimire, Nirmal J.},
  title   = {Altermagnetism in the layered intercalated transition metal dichalcogenide {CoNb$_4$Se$_8$}},
  journal = {Nat. Commun.},
  volume  = {16},
  number  = {1},
  pages   = {4399},
  year    = {2025},
  doi     = {10.1038/s41467-025-58642-4}
}

@misc{dale2026relativisticnonrelativisticspinsplitting,
      title={Relativistic and nonrelativistic spin splitting above and below the {Fermi} level in a $g$-wave altermagnet}, 
      author={Nicholas Dale and Omar A. Ashour and Marc Vila and Resham B. Regmi and Justin Fox and Cameron W. Johnson and Edward S. Barnard and Alexei Fedorov and Alexander Stibor and Nirmal J. Ghimire and Sinéad M. Griffin},
      year={2024},
      note = {arXiv:2411.18761},
      url={https://arxiv.org/abs/2411.18761}, 
}

@article{graham2025localprobeevidencesupporting,
  title = {Local probe evidence supporting altermagnetism in {Co$_{1/4}$NbSe$_2$}},
  author = {Graham, J. N. and Hicken, T. J. and Regmi, Resham Babu and Janoschek, M. and Mazin, I. and Luetkens, H. and Ghimire, N. J. and Guguchia, Z.},
  journal = {Phys. Rev. Res.},
  volume = {8},
  number = {2},
  pages = {023361},
  numpages = {12},
  year = {2026},
  month = {Jun},
  publisher = {American Physical Society},
  doi = {10.1103/6898-s17c}
}

@article{candelora2025discoveryintertwinedspincharge,
  author  = {Candelora, Christopher and Xu, Muxian and Cheng, Siyu and De Vita, Alessandro and Romanin, Davide and Bigi, Chiara and Petersen, My Bang and LaFleur, Alexander and Castro, Wilber Alfaro and Motti, Federico and Orgiani, Pasquale and Vinai, Giovanni and Calandra, Matteo and Miwa, Jill and Hwang, Younghun and Wang, Ziqiang and Mazzola, Federico and Zeljkovic, Ilija},
  title   = {Discovery of magnetic-field-tunable density modulations and spin tilting in a layered altermagnet},
  journal = {Commun. Mater.},
  volume  = {7},
  number  = {1},
  pages   = {74},
  year    = {2026},
  doi     = {10.1038/s43246-026-01081-5}
}

@article{devita2026robustspinsplittingfermiology,
  author  = {De Vita, Alessandro and Bigi, Chiara and Romanin, Davide and Watson, Matthew D. and Polewczyk, Vincent and Zonno, Marta and Bertran, Fran{\c{c}}ois and Forcella, Pietro M. and Petersen, My Bang and Motti, Federico and Vinai, Giovanni and Tuniz, Manuel and Cilento, Federico and Cuoco, Mario and Andersen, Brian M. and Kreisel, Andreas and D'Onofrio, Luciano Jacopo and Clark, Oliver J. and Edmonds, Mark T. and Candelora, Christopher and Xu, Muxian and Cheng, Siyu and LaFleur, Alexander and Antonelli, Tommaso and Sangiovanni, Giorgio and Del Re, Lorenzo and Vobornik, Ivana and Fujii, Jun and Miletto Granozio, Fabio and Sambri, Alessia and Di Gennaro, Emiliano and Jacobsen, Jeppe B. and Jacobsen, Henrik and Cojocariu, Iulia and Szpytma, Marcin and Locatelli, Andrea and Mentes, Tevfik and Song, Won Seop and Kim, Jun Sung and Jamet, Matthieu and Jacquot, Jean-Fran{\c{c}}ois and Orgiani, Pasquale and Ernstorfer, Ralph and Zeljkovic, Ilija and Hwang, Younghun and Calandra, Matteo and Miwa, Jill A. and Mazzola, Federico},
  title   = {Robust spin splitting and fermiology in the layered altermagnet {CoNb$_4$Se$_8$}},
  journal = {Adv. Mater.},
  volume  = {38},
  number  = {65},
  pages   = {e75367},
  year    = {2026},
  doi     = {10.1002/adma.75367}
}

@misc{dayroberts2026altermagneticmaterialslibraryintercalated,
      title={An altermagnetic materials library in intercalated transition-metal dichalcogenides}, 
      author={Ezra Day-Roberts and Huan Wu and Onur Erten and A. S Botana},
      year={2026},
      note = {arXiv:2601.02481},
      url={https://arxiv.org/abs/2601.02481}, 
}

@article{Yin2022,
  author  = {Yin, Jia-Xin and Lian, Biao and Hasan, M. Zahid},
  title   = {Topological kagome magnets and superconductors},
  journal = {Nature},
  volume  = {612},
  pages   = {647--657},
  year    = {2022},
  doi     = {10.1038/s41586-022-05516-0}
}

@article{Ye2018,
  author  = {Ye, Linda and Kang, Mingu and Liu, Junwei and von Cube, Felix and Wicker, Christina R. and Suzuki, Takehito and Jozwiak, Chris and Bostwick, Aaron and Rotenberg, Eli and Bell, David C. and Fu, Liang and Comin, Riccardo and Checkelsky, Joseph G.},
  title   = {Massive {Dirac} fermions in a ferromagnetic kagome metal},
  journal = {Nature},
  volume  = {555},
  pages   = {638--642},
  year    = {2018},
  doi     = {10.1038/nature25987}
}

@article{Kang2020,
  author  = {Kang, Mingu and Fang, Shiang and Ye, Linda and Po, Hoi Chun and Denlinger, Jonathan and Jozwiak, Chris and Bostwick, Aaron and Rotenberg, Eli and Kaxiras, Efthimios and Checkelsky, Joseph G. and Comin, Riccardo},
  title   = {Topological flat bands in frustrated kagome lattice {CoSn}},
  journal = {Nat. Commun.},
  volume  = {11},
  number  = {1},
  pages   = {4004},
  year    = {2020},
  doi     = {10.1038/s41467-020-17465-1}
}

@article{Li2021,
  author  = {Li, Man and Wang, Qi and Wang, Guangwei and Yuan, Zhihong and Song, Wenhua and Lou, Rui and Liu, Zhengtai and Huang, Yaobo and Liu, Zhonghao and Lei, Hechang and Yin, Zhiping and Wang, Shancai},
  title   = {Dirac cone, flat band and saddle point in kagome magnet {YMn$_6$Sn$_6$}},
  journal = {Nat. Commun.},
  volume  = {12},
  number  = {1},
  pages   = {3129},
  year    = {2021},
  doi     = {10.1038/s41467-021-23536-8}
}

@article{Ortiz2020,
  author  = {Ortiz, Brenden R. and Teicher, Samuel M. L. and Hu, Yong and Zuo, Julia L. and Sarte, Paul M. and Schueller, Emily C. and Abeykoon, A. M. Milinda and Krogstad, Matthew J. and Rosenkranz, Stephan and Osborn, Raymond and Seshadri, Ram and Balents, Leon and He, Junfeng and Wilson, Stephen D.},
  title   = {{CsV$_3$Sb$_5$}: A {$\mathbb{Z}_2$} topological kagome metal with a superconducting ground state},
  journal = {Phys. Rev. Lett.},
  volume  = {125},
  number  = {24},
  pages   = {247002},
  year    = {2020},
  doi     = {10.1103/PhysRevLett.125.247002}
}

@article{Wu2024Co9Te16,
  author  = {Wu, Qilong and Quan, Wenzhi and Pan, Shuangyuan and Hu, Jingyi and Zhang, Zehui and Wang, Jian and Zheng, Feipeng and Zhang, Yanfeng},
  title   = {Atomically thin kagome-structured {Co$_9$Te$_{16}$} achieved through self-intercalation and its flat band visualization},
  journal = {Nano Lett.},
  volume  = {24},
  number  = {25},
  pages   = {7672--7680},
  year    = {2024},
  doi     = {10.1021/acs.nanolett.4c01526}
}

@article{Hayami-Kusunose-MomentumDependentSpinSplitting-2019,
  author  = {Hayami, Satoru and Yanagi, Yuki and Kusunose, Hiroaki},
  title   = {Momentum-dependent spin splitting by collinear antiferromagnetic ordering},
  journal = {J. Phys. Soc. Jpn.},
  volume  = {88},
  number  = {12},
  pages   = {123702},
  year    = {2019},
  doi     = {10.7566/JPSJ.88.123702}
}

@article{Yuan-Zunger:2020,
  author  = {Yuan, Lin-Ding and Wang, Zhi and Luo, Jun-Wei and Rashba, Emmanuel I. and Zunger, Alex},
  title   = {Giant momentum-dependent spin splitting in centrosymmetric low-{$Z$} antiferromagnets},
  journal = {Phys. Rev. B},
  volume  = {102},
  number  = {1},
  pages   = {014422},
  year    = {2020},
  doi     = {10.1103/PhysRevB.102.014422}
}

@article{Smejkal-Sinova:2020,
  author  = {{\v S}mejkal, Libor and Gonz{\'a}lez-Hern{\'a}ndez, Rafael and Jungwirth, Tom{\'a}{\v s} and Sinova, Jairo},
  title   = {Crystal time-reversal symmetry breaking and spontaneous {Hall} effect in collinear antiferromagnets},
  journal = {Sci. Adv.},
  volume  = {6},
  number  = {23},
  pages   = {eaaz8809},
  year    = {2020},
  doi     = {10.1126/sciadv.aaz8809}
}

@article{Smejkal-Jungwirth-ConventionalFerromagnetismAntiferromagnetism-2022,
  author  = {{\v S}mejkal, Libor and Sinova, Jairo and Jungwirth, Tomas},
  title   = {Beyond conventional ferromagnetism and antiferromagnetism: A phase with nonrelativistic spin and crystal rotation symmetry},
  journal = {Phys. Rev. X},
  volume  = {12},
  number  = {3},
  pages   = {031042},
  year    = {2022},
  doi     = {10.1103/PhysRevX.12.031042}
}

@article{Chen-Liu-EnumerationRepresentationTheory-2024,
  author  = {Chen, Xiaobing and Ren, Jun and Zhu, Yanzhou and Yu, Yutong and Zhang, Ao and Liu, Pengfei and Li, Jiayu and Liu, Yuntian and Li, Caiheng and Liu, Qihang},
  title   = {Enumeration and representation theory of spin space groups},
  journal = {Phys. Rev. X},
  volume  = {14},
  number  = {3},
  pages   = {031038},
  year    = {2024},
  doi     = {10.1103/PhysRevX.14.031038}
}

@article{Cheong2025AltermagnetismClassification,
  author  = {Cheong, Sang-Wook and Huang, Fei-Ting},
  title   = {Altermagnetism classification},
  journal = {npj Quantum Mater.},
  volume  = {10},
  number  = {1},
  pages   = {38},
  year    = {2025},
  doi     = {10.1038/s41535-025-00756-5}
}

@article{Jungwirth-Smejkal-AltermagnetismUnconventionalSpinordered-2025,
  author  = {Jungwirth, Tom{\'a}{\v s} and Fernandes, Rafael M. and Fradkin, Eduardo and MacDonald, Allan H. and Sinova, Jairo and {\v S}mejkal, Libor},
  title   = {Altermagnetism: An unconventional spin-ordered phase of matter},
  journal = {Newton},
  volume  = {1},
  pages   = {100162},
  year    = {2025},
  doi     = {10.1016/j.newton.2025.100162}
}

@article{Krempasky-Jungwirth:2024,
  author  = {Krempask{\'y}, J. and {\v S}mejkal, L. and D'Souza, S. W. and Hajlaoui, M. and Springholz, G. and Uhl{\'i}{\v r}ov{\'a}, K. and Alarab, F. and Constantinou, P. C. and Strocov, V. and Usanov, D. and Pudelko, W. R. and Gonz{\'a}lez-Hern{\'a}ndez, R. and Birk Hellenes, A. and Jansa, Z. and Reichlov{\'a}, H. and {\v S}ob{\'a}{\v n}, Z. and Gonzalez Betancourt, R. D. and Wadley, P. and Sinova, J. and Kriegner, D. and Min{\'a}r, J. and Dil, J. H. and Jungwirth, T.},
  title   = {Altermagnetic lifting of {Kramers} spin degeneracy},
  journal = {Nature},
  volume  = {626},
  number  = {7999},
  pages   = {517--522},
  year    = {2024},
  doi     = {10.1038/s41586-023-06907-7}
}

@article{PhysRevLett.132.036702,
  author  = {Lee, Suyoung and Lee, Sangjae and Jung, Saegyeol and Jung, Jiwon and Kim, Donghan and Lee, Yeonjae and Seok, Byeongjun and Kim, Jaeyoung and Park, Byeong Gyu and {\v S}mejkal, Libor and Kang, Chang-Jong and Kim, Changyoung},
  title   = {Broken {Kramers} degeneracy in altermagnetic {MnTe}},
  journal = {Phys. Rev. Lett.},
  volume  = {132},
  number  = {3},
  pages   = {036702},
  year    = {2024},
  doi     = {10.1103/PhysRevLett.132.036702}
}

@article{Reimers-Jourdan:2023,
  author  = {Reimers, Sonka and Odenbreit, Lukas and {\v S}mejkal, Libor and Strocov, Vladimir N. and Constantinou, Procopios and Hellenes, Anna Birk and Jaeschke Ubiergo, Rodrigo and Campos, Warlley H. and Bharadwaj, Venkata K. and Chakraborty, Atasi and Denneulin, Thibaud and Shi, Wen and Dunin-Borkowski, Rafal E. and Das, Suvadip and Kl{\"a}ui, Mathias and Sinova, Jairo and Jourdan, Martin},
  title   = {Direct observation of altermagnetic band splitting in {CrSb} thin films},
  journal = {Nat. Commun.},
  volume  = {15},
  number  = {1},
  pages   = {2116},
  year    = {2024},
  doi     = {10.1038/s41467-024-46476-5}
}

@article{Ding-Shen-LargeBandsplittingWave-2024,
  author  = {Ding, Jianyang and Jiang, Zhicheng and Chen, Xiuhua and Tao, Zicheng and Liu, Zhengtai and Li, Tongrui and Liu, Jishan and Sun, Jianping and Cheng, Jinguang and Liu, Jiayu and Yang, Yichen and Zhang, Runfeng and Deng, Liwei and Jing, Wenchuan and Huang, Yu and Shi, Yuming and Ye, Mao and Qiao, Shan and Wang, Yilin and Guo, Yanfeng and Feng, Donglai and Shen, Dawei},
  title   = {Large band splitting in $g$-wave altermagnet {CrSb}},
  journal = {Phys. Rev. Lett.},
  volume  = {133},
  number  = {20},
  pages   = {206401},
  year    = {2024},
  doi     = {10.1103/PhysRevLett.133.206401}
}

@article{Jiang-Qian-MetallicRoomtemperatureDwave-2025,
  author  = {Jiang, Bei and Hu, Mingzhe and Bai, Jianli and Song, Ziyin and Mu, Chao and Qu, Gexing and Li, Wan and Zhu, Wenliang and Pi, Hanqi and Wei, Zhongxu and Sun, Yu-Jie and Huang, Yaobo and Zheng, Xiquan and Peng, Yingying and He, Lunhua and Li, Shiliang and Luo, Jianlin and Li, Zheng and Chen, Genfu and Li, Hang and Weng, Hongming and Qian, Tian},
  title   = {A metallic room-temperature $d$-wave altermagnet},
  journal = {Nat. Phys.},
  volume  = {21},
  pages   = {754--759},
  year    = {2025},
  doi     = {10.1038/s41567-025-02822-y}
}

@article{Zhang-Chen-CrystalsymmetrypairedSpinValley-2025,
  author  = {Zhang, Fayuan and Cheng, Xingkai and Yin, Zhouyi and Liu, Changchao and Deng, Liwei and Qiao, Yuxi and Shi, Zheng and Zhang, Shuxuan and Lin, Junhao and Liu, Zhengtai and Ye, Mao and Huang, Yaobo and Meng, Xiangyu and Zhang, Cheng and Okuda, Taichi and Shimada, Kenya and Cui, Shengtao and Zhao, Yue and Cao, Guang-Han and Qiao, Shan and Liu, Junwei and Chen, Chaoyu},
  title   = {Crystal-symmetry-paired spin--valley locking in a layered room-temperature metallic altermagnet candidate},
  journal = {Nat. Phys.},
  volume  = {21},
  pages   = {760--767},
  year    = {2025},
  doi     = {10.1038/s41567-025-02864-2}
}

@article{Bilbao-ksubgroupsmag,
  author  = {Perez-Mato, J. M. and Gallego, S. V. and Tasci, E. S. and Elcoro, L. and de la Flor, G. and Aroyo, M. I.},
  title   = {Symmetry-based computational tools for magnetic crystallography},
  journal = {Annu. Rev. Mater. Res.},
  volume  = {45},
  pages   = {217--248},
  year    = {2015},
  doi     = {10.1146/annurev-matsci-070214-021008}
}

@article{RodriguezCarvajal2025FullProf,
  author  = {Rodr{\'i}guez-Carvajal, Juan and Gonz{\'a}lez-Platas, Javier and Katcho, Nebil A.},
  title   = {Magnetic structure determination and refinement using {FullProf}},
  journal = {Acta Crystallogr. B},
  volume  = {81},
  number  = {3},
  pages   = {302--317},
  year    = {2025},
  doi     = {10.1107/S2052520625003944}
}

@article{TersoffHamann1985,
  author  = {Tersoff, J. and Hamann, D. R.},
  title   = {Theory of the scanning tunneling microscope},
  journal = {Phys. Rev. B},
  volume  = {31},
  number  = {2},
  pages   = {805--813},
  year    = {1985},
  doi     = {10.1103/PhysRevB.31.805}
}

@article{Dudarev1998,
  author  = {Dudarev, S. L. and Botton, G. A. and Savrasov, S. Y. and Humphreys, C. J. and Sutton, A. P.},
  title   = {Electron-energy-loss spectra and the structural stability of nickel oxide: An {LSDA+U} study},
  journal = {Phys. Rev. B},
  volume  = {57},
  number  = {3},
  pages   = {1505--1509},
  year    = {1998},
  doi     = {10.1103/PhysRevB.57.1505}
}

@manual{Bruker2022APEX4,
  author       = {{Bruker}},
  title        = {{APEX4}, {AXScale}, and {SAINT}},
  organization = {Bruker AXS, Inc.},
  address      = {Madison, WI, USA},
  year         = {2022}
}

@article{Sheldrick2015SHELXT,
  author  = {Sheldrick, George M.},
  title   = {{SHELXT}--{I}ntegrated space-group and crystal-structure determination},
  journal = {Acta Crystallogr. A},
  volume  = {71},
  number  = {1},
  pages   = {3--8},
  year    = {2015},
  doi     = {10.1107/S2053273314026370}
}

\newpage

\newpage

\newpage

\newpage

\newpage

\end{document}